\documentclass[runningheads]{llncs}
\usepackage[T1]{fontenc}
\usepackage{amsmath}
\usepackage{newtxtext}
\usepackage[varvw]{newtxmath}
\usepackage{float}
\usepackage{xspace}
\usepackage{booktabs}
\usepackage{multirow}
\usepackage{graphicx}
\usepackage{enumitem}
\usepackage{microtype}
\usepackage{placeins}
\usepackage{url}
\usepackage{amsmath}
\usepackage{array}
\usepackage{tabularx}
\usepackage{tikz}
\usetikzlibrary{arrows.meta,positioning}

\newcommand{\unsw}{UNSW-NB15\xspace}
\newcommand{\cse}{CSE-CIC-IDS2018\xspace}
\newcommand{\ton}{ToN-IoT\xspace}
\newcommand{\coredata}{\unsw, \cse, and \ton}

\usepackage{booktabs}
\usepackage{array}
\usepackage{longtable}
\usepackage{needspace}
\newcommand{\papertitle}{Benchmark Choices Can Reverse Detector Rankings: A Measurement Study of Network Intrusion Detection}

\usepackage[hidelinks]{hyperref}
\hypersetup{pdftitle={\papertitle},pdfauthor={Zeeshan Zulkifl Shah, Muhammad Ikram, Mohamed Ali Kaafar, Hassan Asghar, Ahmed Salman},pdfsubject={},pdfkeywords={Network intrusion detection, network measurement, benchmark evaluation}}
\begin{document}
\raggedbottom
\title{\papertitle}
\titlerunning{A Measurement Study of Network Intrusion Detection}
\author{Zeeshan Zulkifl Shah\inst{1} \and Muhammad Ikram\inst{1} \and
Mohamed Ali Kaafar\inst{1} \and Hassan Asghar\inst{1} \and Ahmed Salman\inst{2}}
\authorrunning{Z. Z. Shah et al.}
\institute{Macquarie University, Australia \and University of Oxford, United Kingdom}

\maketitle
\begin{abstract}
Public benchmarks underpin comparisons of network intrusion detection systems, yet a dataset name and a score do not fully describe the comparison being made. We connect a literature study of benchmark use and reporting with controlled measurements on harmonised NetFlow variants of UNSW-NB15, CSE-CIC-IDS2018 and ToN-IoT. Estimated experimental use within a defined corpus of 12,869 papers is 19.84\%, 8.44\% and 7.23\%, respectively; incomplete evidence limits how precisely several evaluation practices can be characterised. Despite the shared representation, a classifier identifies the source dataset of benign traffic with Macro-F1 0.995, showing that attack composition alone cannot explain the population differences. With fixed model settings, replacing random flow assignment with chronological separation reverses the Logistic Regression/Random Forest ranking on CSE but has negligible effect on UNSW. CSE's chronological test also contains attack categories absent from training. A validation-based configuration search retains the reversal at threshold 0.5, whereas validation-selected thresholds remove it; both models still miss about 90\% of attacks. Class definitions, evaluation prevalence and transfer direction further affect detector comparisons. A structured assessment of claims in 24 papers illustrates how claim scope and the choice of supporting evidence affect interpretation. Together, these findings show why the data artifact, population, task, evaluation boundary, selection procedure, operating point and class-specific errors must accompany a reported score. They provide an evidence-based account of interpretable NIDS comparisons rather than a universal ranking of detectors or datasets.

\end{abstract}
\section{Introduction}
\label{sec:introduction}
Public benchmarks make it possible to compare network intrusion detection systems (NIDS) on shared data. A higher benchmark score, however, does not necessarily identify a detector that will perform better on later traffic or another network. The comparison also depends on which traffic is retained, how labels are defined, where training ends and testing begins, and how model scores are converted into decisions. These dependencies matter when interpreting a reported improvement or deciding whether it supports a broader security claim~\cite{sommer2010closedworld,arp2022dosdonts}.

A result from our study illustrates the problem. On \cse, Random Forest (RF) achieves Macro-F1 0.9821 when individual flows are randomly assigned to partitions, ahead of Logistic Regression (LR) at 0.9271. Training on earlier traffic and testing on later traffic instead gives 0.4801 for RF and 0.5643 for LR. The ordering reverses without changing the model configurations or the decision threshold. The same change of partitioning has negligible effect on \unsw. A dataset-level score comparison therefore leaves an important question unanswered: under which evaluation conditions does the apparent advantage hold?

The reversal matters because it changes the conclusion of a detector comparison, but its interpretation depends on the errors behind the score. The chronological CSE test contains native attack categories absent from training, and RF at threshold 0.5 performs almost like an always-benign classifier. A small validation-based configuration search retains the reversal at 0.5, whereas validation-selected thresholds give RF a slight advantage. Both selected systems still miss about 90\% of attacks. A higher rank therefore answers a relative-performance question without establishing that a detector recognises the attacks of interest. We examine population composition, score ordering and decision errors together to distinguish these outcomes.

This is a measurement problem as well as a modelling problem. Work on temporal and population bias in security evaluation~\cite{pendlebury2019tesseract}, dataset composition in computer vision~\cite{torralba2011datasetbias,recht2019imagenet,engstrom2020replication}, and domain top lists in Internet measurement~\cite{scheitle2018toplists} shows that the substrate of an experiment can affect its conclusions. The top-list study is particularly instructive: it connects use in research with differences between the lists and their consequences for measurements. We apply the same line of inquiry to NIDS benchmarks, connecting their use, the recoverability of experimental conditions, and the consequences of changing those conditions.

For NIDS, incompatible native features can obscure such comparisons. We use harmonised version~3 NetFlow-based (NF-v3) variants of \coredata, which share a feature schema~\cite{sarhan2022standard,luay2026timematters}. This permits detectors to operate on a common input representation without making the underlying traffic or attack meanings equivalent. To determine whether the remaining differences are visible to a learned model, we ask a separate classifier to predict which dataset a flow came from. Restricting this task to benign traffic removes attack composition as an explanation of source identifiability. The classifier remains highly accurate when the datasets contribute equally, raw identifiers are excluded and identical predictor vectors cannot cross partitions. Thus, source information persists in the flow measurements themselves. This motivates testing detector behaviour across populations rather than assuming that a common feature schema makes their scores comparable.

The study combines a literature analysis with controlled detector comparisons. The literature component establishes the relevance of three prespecified benchmark families and examines whether published experiments reveal the conditions needed to interpret their results. The empirical component holds the feature representation fixed while varying selected aspects of population construction, prediction task and evaluation. A final claim--evidence analysis links these measurements to reporting requirements. The resulting research questions form one sequence:
\begin{description}[style=nextline,leftmargin=1.2em,labelindent=0pt,font=\bfseries]
\item[RQ1: Use and recoverability.] How widely are the selected benchmark families used, and which evaluation details can be recovered from published studies?
\item[RQ2: Population differences.] What differences remain after feature harmonisation, and how readily can traffic be attributed to its originating dataset?
\item[RQ3: Evaluation sensitivity.] How do partitioning, prevalence, class definitions, model settings and operating-point selection affect detector scores and rankings?
\item[RQ4: Transfer.] How much performance remains when a source-trained system is applied unchanged to another dataset, and does pooling sources help?
\item[RQ5: Interpretation and reporting.] Which configuration details are needed to interpret a comparison, and which claim or evidence ambiguities obstruct that interpretation?
\end{description}

Our contribution is not the general observation that dataset shift can reduce performance; prior work has established that problem~\cite{cantone2024crossdataset,thanh2026tanids,jin2026benchmarkshift,elangovan2026temporal}. We quantify how several defensible choices alter the conclusion drawn from a comparison, including cases where they have little effect. The fixed-configuration comparisons measure sensitivity to benchmark construction, the validation-selected comparisons examine dependence on learning and decision policies, and the claim assessment connects evidence to its stated scope. Together, they support a practical reporting specification: a result should identify its population, task, learning and selection procedure, operating point and evaluation boundary, so that a reader can judge what changed and which conclusion is supported.

\section{Background and Related Work}
\label{sec:background}
\paragraph{Evaluation validity.}
Sommer and Paxson identified the gap between closed-world machine-learning evaluation and operational intrusion detection~\cite{sommer2010closedworld}. A review of 276 anomaly-detection studies documented recurring weaknesses in experimental practice~\cite{tavallaee2010credible}. TESSERACT examined spatial and temporal bias in malware classification, while Arp et al. catalogued broader pitfalls in security-ML evaluation~\cite{pendlebury2019tesseract,arp2022dosdonts}. These studies motivate evaluating the capability actually claimed, rather than treating a held-out score as a general measure of effectiveness.

Internet-measurement studies make a related distinction between the object measured and the substrate used to measure it. Scheitle et al. distinguish experimental use of domain top lists from mere mention and show that list construction changes downstream findings~\cite{scheitle2018toplists}. Steurer et al. show that incomplete DNS exploration affects some conclusions more than others~\cite{steurer2025dnstree}; Wang et al. find dataset-dependent benefits from traffic-classification augmentation~\cite{wang2024augmentation}. We connect this measurement perspective to the interpretation of NIDS detector comparisons.

\paragraph{Benchmark coverage and representation.}
NIDS datasets differ in collection environments, attack coverage, labelling and feature extraction~\cite{shiravi2012benchmark,ring2019survey,ashraf2026survey}. Goldschmidt and Chud\'a survey 89 public datasets and their limitations~\cite{goldschmidt2025datasets}. The more recent Cybersecurity Dataset Observatory provides a maintained catalogue of original traffic datasets and derivatives~\cite{cerasuolo2026observatory}. Such resources support dataset discovery and selection. Our literature question is different: within a specified population of empirical papers, how often are three selected families actually used, and what evaluation evidence can be recovered? The literature corpus analysed in RQ1 has a fixed publication cutoff of 26 August 2026; the Observatory provides complementary dataset-discovery context.

The three families cover different traffic settings. \unsw combines benign and attack traffic from the UNSW Canberra Cyber Range~\cite{moustafa2015unsw}; \cse uses a profile-driven testbed with its own hosts and attack scenarios~\cite{cic2018official}; and \ton includes traffic from an IoT/industrial-IoT edge--fog--cloud testbed~\cite{moustafa2021tonnetwork}. Common NetFlow features reduce incompatibility between their native representations~\cite{sarhan2022standard}. NF-v3 adds temporal attributes~\cite{luay2026timematters}, enabling the common representation used here. Representation control is not population control: collection conditions and label meanings can still differ.

\paragraph{Transfer and explanatory analysis.}
Cantone et al. document substantial cross-dataset degradation~\cite{cantone2024crossdataset}. TAN-IDS distinguishes in-domain, direct-transfer, mixed-domain and limited-label adaptation settings~\cite{thanh2026tanids}. Jin and Lee examine chronological evaluation, source-only transfer and calibration~\cite{jin2026benchmarkshift}, while Elangovan et al. study temporal, cross-domain and held-out-dataset generalisation~\cite{elangovan2026temporal}. ShortcutCatcher goes further in encrypted-traffic classification by using a separate verification scenario to identify and mitigate feature shortcuts~\cite{zhao2026shortcutcatcher}. Our source-classification experiment does not perform that causal or feature-removal analysis. Instead, we measure how population, task and decision-policy choices change the meaning and ordering of NIDS results, and diagnose selected outcomes through class support and errors.

Cross-network transfer and attack novelty concern different evaluation boundaries. A detector may encounter a familiar attack on a different network, so a source-to-target comparison does not by itself test previously unseen behaviour. Testing that capability requires withholding the relevant behaviour from training and every selection stage that could use it. A historical zero-day claim additionally needs evidence that the attack or vulnerability was unknown or unavailable at the relevant development cutoff~\cite{ping2022openset,guo2023zeroday}. RQ5 uses these distinctions to match each claim to the evaluation capable of supporting it.

\section{Methodology}
\label{sec:study-design}
The study uses two complementary kinds of evidence. The literature analysis measures use of benchmark families and the recoverability of published evaluation conditions. The experiments measure properties of three specific data artifacts and the sensitivity of detector comparisons. These populations are not interchangeable: estimated use of the UNSW family, for example, is not estimated use of the exact NF-v3 file evaluated here. Section~\ref{sec:rq1} explains the literature sampling and evidence definitions; this section specifies the empirical comparisons.

The empirical design separates changes to the benchmark from changes to the detector's selection procedure. Fixed-configuration comparisons use declared model settings while varying selected aspects of partitioning, prevalence or task construction. A validation-selected analysis uses the same random and chronological memberships to examine sensitivity to model settings and decision thresholds. Class supports, constant-prediction references and class-specific errors explain what these comparisons measure. RQ5 combines expert annotations with source-based adjudication of selected claims to identify the information needed to connect a reported result to its intended scope.

\subsection{Dataset Selection and Feature Representation}
\label{sec:design-artifacts}
We selected \coredata\ before estimating their use in the literature. The selection provides a bounded comparison across three established benchmark settings for which harmonised NF-v3 representations are available. It is not an exhaustive dataset survey or a claim that these are the three most-used benchmarks. RQ1 measures their relevance within the defined literature corpus; RQ2--RQ4 evaluate their specified artifacts.

Each NF-v3 artifact contains 53 NetFlow features, a binary benign/attack label and native attack-category labels~\cite{sarhan2022standard,luay2026timematters}. We construct and save study-specific experimental partitions rather than use a dataset's official split. Appendix~\ref{app:reproducibility} gives the file identifiers and deterministic membership rules needed to reproduce them.

The primary \emph{35-feature numerical view} excludes raw IP addresses, absolute timestamps, ports, protocol/application codes, DNS transaction IDs and two byte-rate fields containing non-finite values. It retains packet and byte counts, durations, inter-arrival statistics, time to live, throughput, retransmissions and TCP windows. This view is used for the primary LR/RF experiments and dataset-source classification. A secondary \emph{48-feature view} excludes only addresses, absolute timestamps and DNS transaction IDs. It supports distribution analysis and a source-classification sensitivity check; non-finite modelling inputs are treated as missing.

Within-dataset multiclass experiments use the dataset's native class set. Transfer uses the coarser benign/attack task because a verified correspondence between native attack categories is unavailable. The binary target is shared, but the attacks and benign populations represented by those labels can differ across datasets.

\subsection{Dataset-Source Classification}
\label{sec:method-source}
This experiment asks which dataset a flow comes from, not whether it is malicious. Its three classes are CSE, ToN and UNSW. We perform the task once on all traffic and once on benign traffic only, selecting equal numbers of observations from each source. Thus, an unequal frequency of source labels cannot by itself explain the classification score.

Identical 35-feature vectors are grouped across all three datasets and assigned together to training, validation or test. Their source labels are not changed: grouping controls partition membership, not class identity. This prevents an identical predictor vector from occurring in different partitions. Initial assignment uses 60/20/20 proportions, followed by selection of 180,000 training, 60,000 validation and 60,000 test rows per source.

A deterministic hash of the ordered predictors determines group assignment. A second hash orders eligible rows within each source/partition quota, allowing the selection to be reproduced. Native and binary labels enter this latter ordering only; they are neither predictors nor class-balancing quotas. We retain saved memberships rather than rely on future implementations of the hash function. Appendix~\ref{app:reproducibility} gives the DuckDB version, typed inputs and tie rules.

\subsection{Detectors, Preprocessing and Metrics}
\label{sec:design-models}
LR and RF provide linear and nonlinear reference models. The fixed-configuration comparisons use the same settings across conditions (Table~\ref{tab:model-config}, Appendix~\ref{app:reproducibility}) with scikit-learn~1.9.0~\cite{pedregosa2011scikit}. For both models, medians learned on training data replace missing values, and binary missingness indicators record which inputs were missing before imputation. LR additionally standardises features using training means and scales. No preprocessing parameters are fitted on validation or test observations.

A supplementary shallow Transformer examines selected temporal and transfer patterns. Each target flow receives at most seven strictly earlier-starting context flows from its bidirectional endpoint/port/protocol group and 60-second segment. Context cannot cross partitions or include equal-time flows. Its 35 numerical inputs are imputed and standardised on training data, without the additional missingness indicators. The two-layer encoder uses 64-dimensional representations, four attention heads, width-128 feed-forward blocks and a target-token binary classification head. Validation binary cross-entropy selects the checkpoint; early stopping operates within a maximum of 25 epochs. Three seeds and threshold 0.5 are used. Appendix~\ref{app:transformer} gives the full optimiser and context rules and the separate result tables. Different preprocessing, context and some target memberships make this supplementary corroboration, not a controlled architecture ranking.

The primary metric is
\[
\mathrm{MacroF1}=\frac{1}{K}\sum_{k=1}^{K}F1_k,
\]
where $K$ is the evaluated class count and $F1_k$ is the F1 score for class $k$. Binary Macro-F1 averages benign F1 and attack F1 equally; it does not average the native attack categories. Multiclass Macro-F1 uses the complete class set retained for that condition, assigning zero to undefined class-specific scores. A retained class absent from test therefore contributes zero. A separately labelled, post-hoc observed-support summary averages the same per-class scores only over classes present in test. Accuracy, balanced accuracy, Matthews correlation coefficient (MCC) and class-specific scores provide complementary views.

Attack is the positive class for the area under the precision--recall curve (PR-AUC). PR-AUC uses trapezoidal integration throughout the reported chronology and transfer comparisons, rather than average precision. The false-positive rate is
\[
\mathrm{FPR}=\frac{FP}{FP+TN},
\]
where $FP$ and $TN$ count benign flows predicted as attack and benign. We use false-alarm rate (FAR) for the same quantity. Attack recall is the fraction of actual attacks predicted as attack. The fixed-configuration binary systems predict attack when their estimated attack probability is at least 0.5.

A contrast is $\Delta M_{A-B}=M_A-M_B$, where $M$ is the stated metric and $A,B$ name the two conditions. RF values are means and sample standard deviations across three seeds; paired contrasts use seedwise differences. LR is deterministic under its specified training configuration. These conventions describe training randomness on fixed samples, not variability over folds, time cutoffs or networks. In the weighted multiclass comparisons, LR training runs that do not converge within the 1,000-iteration optimiser limit are excluded. That limit is separate from the Transformer's epoch limit.

\subsection{Within-Dataset Comparisons}
\label{sec:design-governance}
Each condition contains 180,000 training, 60,000 validation and 60,000 test rows per dataset. The \emph{random-row} condition assigns individual flow records without requiring time or entity separation. It is a reference construction, not evidence of future-traffic generalisation. The alternative conditions change specific dependencies:

\paragraph{Chronological separation.}
Flows with start time $t<q_{60}$ enter training, $q_{60}\le t<q_{80}$ validation, and $t\ge q_{80}$ test; $q_{60}$ and $q_{80}$ are the dataset's 60th and 80th start-time percentiles. All participating timestamps are valid, and equal timestamps stay in one partition. This measures performance across the resulting temporal populations. Time can co-vary with attack composition, endpoints, services and prevalence.

\paragraph{Communication-pair separation.}
Each undirected source--destination IP pair is assigned to one partition before quota sampling. Addresses determine groups but are not predictors. A host may communicate with several partners, so preventing pair overlap is not the same as preventing all host or native-session overlap.

\paragraph{Exact-duplicate control.}
We remove repeated 53-feature/native-label tuples before random partitioning. This differs from grouping identical 35-feature predictor vectors in source classification. Two records that differ in a discarded field can become identical after projection to the smaller view. Consequently, full-record duplicate removal need not eliminate reduced-view collisions. Recurrence of a network pattern is not automatically leakage; this condition tests one explicit definition of repetition.

\paragraph{Evaluation prevalence.}
Each fixed binary detector is evaluated on its natural test population and a prespecified nested 50/50 subset. All minority-class rows are retained, with an equal number of majority-class rows selected deterministically. Neither selection nor threshold depends on model errors; preprocessing and detector parameters remain unchanged. The natural test result remains the reference. The subset quantifies sensitivity to evaluation composition, not performance at an assumed deployment prevalence, and finite subset selection can change within-class composition as well as the class ratio.

\paragraph{Class definitions and support.}
Starting from the same random-row partitions, we compare weighting, aggregation, removal and binary versus multiclass targets. Classes with fewer than 100 training rows are designated low-support before evaluation. This threshold defines the sensitivity analysis, not a universal definition of rarity. Retaining these classes documents the native task; their small supports do not justify reliable rare-attack performance claims. Merging or removing them changes the task, so any increase is not an improvement on the unchanged problem.

\subsection{Cross-Dataset Transfer}
\label{sec:method-transfer}
The primary transfer experiments reuse the all-traffic source-classification memberships. A source-trained detector includes its preprocessing as well as its model parameters; both are applied unchanged to another dataset. Target observations are not used for fitting, calibration, configuration selection or adaptation. Every incoming LR/RF model is evaluated on the same 60,000 test rows for a given target.

For a target-specific reference, we also train a model on that target's own training split and evaluate it on the same held-out target rows. These within-dataset references occupy the diagonal of the transfer matrix. They are not trained on the target test set. Pooled leave-one-domain-out training combines two sources (360,000 training and 120,000 validation rows) and evaluates the third dataset's unchanged test population, excluding that target from all learned stages. Model settings and operating points are fixed before final evaluation.

\subsection{Class-Support Diagnostics and Validation-Based Sensitivity}
\label{sec:method-postreview-tuning}
Class-support tables describe which native attack categories occur in each selected random and chronological partition. Constant-prediction references and class-specific errors then distinguish a favourable aggregate score from successful attack detection. These summaries use the saved memberships and results without changing the populations being compared.

The validation-selected analysis examines CSE and UNSW, the datasets with the large and negligible fixed-configuration chronology contrasts. It uses the same random and chronological memberships, 35 predictors and training-only preprocessing as the fixed-setting comparison. Candidate configurations and operating points are selected separately for each dataset--partition condition, so this analysis evaluates a learning procedure rather than one fixed model setting. No additional time cutoff, ToN condition or transfer experiment is included.

For each dataset--partition condition, LR considers $C\in\{0.1,1,10\}$, where $C$ is inverse regularisation strength. RF considers three 200-tree settings: unrestricted depth with a minimum leaf size of 2; depth 16 with a minimum leaf size of 2; and unrestricted depth with a minimum leaf size of 10. Configuration selection maximises validation binary Macro-F1 at threshold 0.5. RF selection uses one fixed seed, and the chosen setting is trained with two additional seeds. The four conditions therefore require 32 training runs and yield 16 selected models; training and validation data are not merged.

Two operating policies use each selected model's scores. P0 retains threshold 0.5. P1 maximises binary Macro-F1 over that model's validation score boundaries, including an all-benign rule and breaking ties in favour of the largest threshold. Configurations and thresholds are determined from validation data before evaluating the selected models on test data. Each selected model supplies one set of test scores, to which both policies are applied. This is sequential configuration-then-threshold selection, not joint or exhaustive optimisation. Native labels are used only to describe support and binary errors within categories. Appendix~\ref{app:postreview-tuning} specifies tie rules, seeds and individual outcomes.

\section{RQ1: Benchmark Use and Recoverable Evaluation Evidence}
\label{sec:rq1}
The literature analysis answers two different questions. First, how often do empirical NIDS papers use the three selected benchmark families? Second, for the uses examined, can a reader establish the artifact and evaluation conditions behind the reported result? Use establishes relevance; recoverability establishes how precisely the comparison can be interpreted. Neither citation counts nor a dataset name alone answer both questions.

A \emph{benchmark family} comprises an original named dataset and attributable derivatives or variants. Two papers can therefore use the same family without using the same file, features, classes or split. The use analysis has a paper-level denominator, while verification and the reporting analysis use \emph{paper--dataset-use records}. A paper using two families contributes to both corresponding use estimates, and its two experimental uses can have different methodological descriptions.

\subsection{Corpus Construction and Use Verification}
\label{sec:rq1-corpus}
We searched English-language, peer-reviewed journal and conference papers published from 1 January 2021 to 26 August 2026. Dataset-agnostic queries cover empirical machine-learning detection of network intrusions or malicious traffic in Scopus, Web of Science, IEEE Xplore, ACM Digital Library, ScienceDirect and SpringerLink. A second search targets aliases of the three selected families and named derivatives. Only eligible papers retrieved by the broad search enter the primary use denominator. Alias-only records help discover relevant work but do not enlarge that denominator; otherwise a search for particular datasets would inflate their apparent use. This follows the explicit-denominator approach of prior Internet-measurement research~\cite{scheitle2018toplists}.

\begin{figure}[!htbp]
\centering
\begin{tikzpicture}[
  box/.style={draw=black!65, rounded corners=1.5pt, fill=black!2,
    align=center, font=\small, text width=4.55cm,
    inner xsep=4pt, inner ysep=3pt},
  wide/.style={box, text width=10.55cm},
  arr/.style={-{Stealth[length=1.6mm]}, line width=.55pt},
  audit/.style={arr, dashed}
]
\node[box] (broad) at (-2.95,0)
  {\textbf{Broad search}\\92,584 raw retrieval occurrences};
\node[box,dashed] (alias) at (2.95,0)
  {\textbf{Target-alias search}\\16,729 raw retrieval occurrences};
\node[wide] (identity) at (0,-1.20)
  {\textbf{Date filtering and identity resolution}\\
   109,313 raw occurrences; 109,202 in-window\\
   48,919 records: 47,903 broad-search; 1,016 alias-only};
\node[wide] (screen) at (0,-2.47)
  {\textbf{Title/abstract screening}\\
   20,795 excluded; 28,124 retained for full-text review};
\node[box] (broadend) at (-2.95,-3.78)
  {\textbf{Broad-search full-text stage}\\
   27,397 records; 12,869 eligible\\
   \textbf{Primary denominator}};
\node[box,dashed] (aliasend) at (2.95,-3.78)
  {\textbf{Alias-only full-text stage}\\
   727 records\\
   Separate discovery stratum};
\draw[arr] (broad.south)--(broad.south |- identity.north);
\draw[audit] (alias.south)--(alias.south |- identity.north);
\draw[arr] (identity.south)--(screen.north);
\draw[arr] ([xshift=-2.95cm]screen.south)--(broadend.north);
\draw[audit] ([xshift=2.95cm]screen.south)--(aliasend.north);
\end{tikzpicture}
\caption{Corpus construction and denominator separation. Only the 12,869 eligible broad-search papers enter the family-use denominator; the dashed alias-only pathway supports separate discovery. Counts denote successive retrieval and screening stages, not verified dataset uses.}
\label{fig:rq1-corpus-flow}
\Description{Broad and target-alias search streams converge at identity resolution and title/abstract screening. The broad-search branch yields 27,397 full-text-stage records and 12,869 eligible papers for the primary denominator; the separate alias-only branch yields 727 full-text-stage records outside the denominator.}
\end{figure}
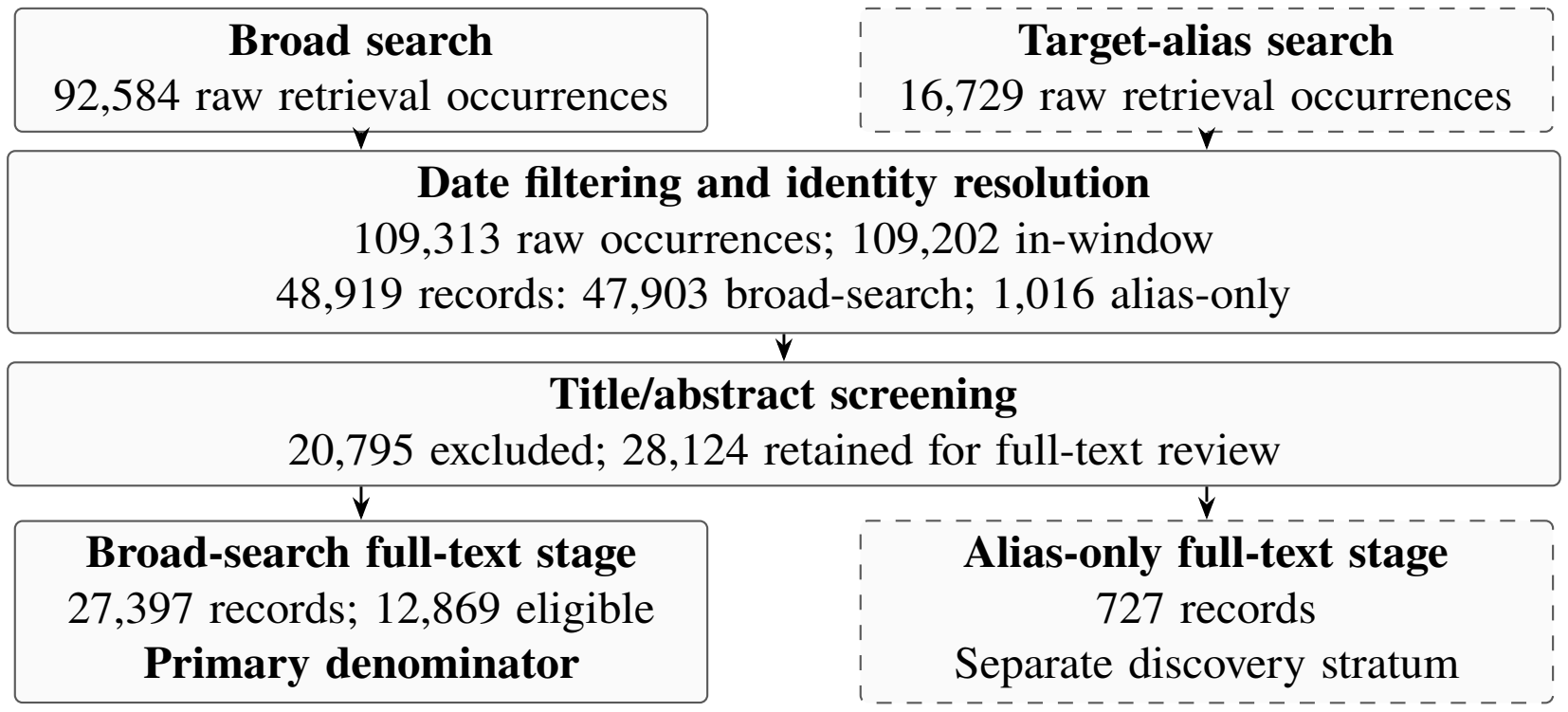

Figure~\ref{fig:rq1-corpus-flow} distinguishes retrieval occurrences, unique records and eligible papers. Removing 111 post-cutoff occurrences from 109,313 leaves 109,202 in-window occurrences. Identity resolution and eligibility assessment yield 12,869 eligible broad-search papers. The 1,016 alias-only registry records, including 727 retained for full-text review, remain outside the denominator.

An eligible paper evaluates a learned detector on network traffic. We exclude reviews without detector experiments, host-only or static malware classification, signature-only studies and dataset-generation papers without detector evaluation. Identifiers and bibliographic evidence link duplicate reports. Preprints are linked to peer-reviewed versions; conference and journal reports are merged only when an explicit version relationship contributes no separately interpretable empirical result. Unresolved relationships remain separate. Experimental use requires evidence of the paper's own evaluation, not a related-work citation.

Screening and extraction used AI assistance, followed by separate quality assurance, selected investigator source checks and adjudication. This was not exhaustive independent-human double coding. When report retrieval or official-source evidence was insufficient, a verification/access exclusion was recorded rather than treating the work as confirmed scientifically ineligible. Search reporting follows PRISMA-S guidance~\cite{rethlefsen2021prismas}. These distinctions constrain the generality of the estimates as well as the interpretation of missing evidence.

\subsection{Estimating Benchmark-Family Use}
\label{sec:rq1-use}
For each family, the design combines an individually verified, enumerated component with a probability sample from a larger candidate-use frame. This avoids interpreting every candidate mention as experimental use while allowing use within that frame to be estimated without verifying every candidate. The two components are disjoint for the family being estimated.

Let $d$ identify a benchmark family, $C_d$ be its enumerated verified-use count, $N_d$ its candidate-frame size, $n_d$ the probability-sample size and $y_d$ the sampled records verifying use. With denominator $D=12,869$ and sampled-use fraction $\widehat p_d=y_d/n_d$, the estimated proportion is
\[
\widehat U_d=\frac{C_d+N_d\widehat p_d}{D}.
\]
The numerator adds known uses to the estimated uses represented by the probability frame. Under the recorded sampling design, the estimated variance is
\[
\widehat{\mathrm{Var}}(\widehat U_d)=
\left(\frac{N_d}{D}\right)^2
\left(1-\frac{n_d}{N_d}\right)
\frac{\widehat p_d(1-\widehat p_d)}{n_d-1}.
\]
The factor $1-n_d/N_d$ corrects for sampling a finite population. The normal 95\% sampling interval is $\widehat U_d\pm1.96$ times its estimated standard error.

For UNSW, CSE and ToN, respectively, the frames contain 3,807, 1,534 and 1,299 records, with 200 sampled per family. Enumerated counts are 136, 89 and 66, and sampled use counts are 127, 130 and 133. Nonqualifying sampled records contribute zero; they are not replaced or assigned new weights. For example, UNSW's estimate is
\[
\frac{136+3,807(127/200)}{12,869}\approx0.1984.
\]
It is an estimated proportion of papers using the family, not a citation rate or a count of experiments on our precise NF-v3 artifact.
\begin{table}[!htbp]
\caption{Dataset-family use in the fixed 12,869-paper corpus (all values in percent).
Sampling intervals condition on the recorded unresolved contributions. Completion
ranges vary 38 unresolved contributions and are not confidence intervals.
Families overlap and are non-additive.}
\label{tab:rq1-usage}
\centering\small
\setlength{\tabcolsep}{4pt}
\begin{tabular}{@{}lrrr@{}}
\toprule
Family & Estimate & Conditional 95\% & Completion range\\
\midrule
UNSW-NB15 & 19.84 & 17.92--21.77 & 18.78--19.99\\
CSE-CIC-IDS2018 & 8.44 & 7.70--9.18 & 7.81--8.44\\
ToN-IoT & 7.23 & 6.62--7.83 & 6.81--7.33\\
\bottomrule
\end{tabular}
\end{table}

Estimated use is 19.84\% for UNSW, 8.44\% for CSE and 7.23\% for ToN (Table~\ref{tab:rq1-usage}). These are overlapping family-specific estimates: their sum is not the fraction of papers using at least one family. They establish that the selected families occur materially in this corpus, but do not rank them against every alternative dataset.

Two uncertainties are reported separately. The sampling intervals condition on the recorded treatment of unresolved use; they exclude search, access and coding error. The \emph{completion ranges} instead vary 38 unresolved paper--family contributions between non-use and use, keeping the design fixed. They show how those assignments change the point estimate and are not additional confidence intervals. The ordering of the three family estimates persists across these completions. Neither quantity measures users missed by the search or candidate-frame construction.

\subsection{Recovering Evaluation Conditions}
\label{sec:rq1-reporting}
\label{sec:rq1-reliability}
The reporting analysis asks what an accessible record establishes about an experiment, not whether its authors used a method we prefer. It covers 918 paper--dataset-use records: 318 enumerated and 600 probability-sampled. Of these uses, 646 are eligible, 234 ineligible and 38 unresolved. Use-level eligibility concerns the particular dataset experiment; it is distinct from whether the parent paper belongs to the empirical-paper corpus. Accordingly, these are neither 918 distinct papers nor a census of all 12,869 papers.

We examine five conditions. \emph{Artifact identity} requires an identifiable experimental dataset/version rather than only a family name. A \emph{reconstructable split} requires enough information to establish training/evaluation membership or its construction. \emph{Temporal/entity separation} requires evidence that the claimed time or grouping boundary is enforced. \emph{Duplicate handling} requires an explicit description of how repetition is treated. \emph{Unchanged external transfer} requires source-fitted preprocessing and detector parameters to be applied to another dataset without target adaptation. Unknown evidence is retained rather than inferred from a model name or a favourable score.

Let $z_{ij}$ indicate whether use record $i$ supplies the evidence required for condition $j$, $e_i$ indicate its eligibility, and $w_i$ be its original design weight. Enumerated records have weight one; probability-sampled records for family $d$ have weight $N_d/200$. These weights reflect the number of frame records represented, not confidence in a paper or judgement. The weighted evidence proportion is
\[
\widehat P_j=\frac{\sum_i w_i e_i z_{ij}}{\sum_i w_i e_i}.
\]
When eligibility or evidence is unresolved, we vary its allowed state while holding known states and original weights fixed. The smallest and largest resulting ratios form an \emph{evidence-identification bound}: the data support a range rather than one precise reporting rate. These bounds are not sampling confidence intervals.
\begin{table}[H]
\caption{\small Reporting-evidence audit. Unweighted counts describe 646
eligible paper--dataset-use records. Fixed-weight ranges also incorporate 38
eligibility-unknown records; they are not confidence intervals or prevalence
estimates for all 12,869 papers. Unknowns include incomplete review and
unavailable or ambiguous evidence, not only unclear reporting.}

\label{tab:rq1b-evidence-bounds}
\centering\small
\setlength{\tabcolsep}{4pt}
\begin{tabularx}{\linewidth}{@{}Xrrrr@{}}
\toprule
\textbf{Documented condition} & \textbf{Yes} & \textbf{No} & \textbf{Unknown} & {\bf Evidence range (\%)}\\
\midrule
Artifact identity &13&0&633&2.40--100\\
Reconstructable split &37&171&438&5.81--77.32\\
Temporal/entity-disjoint evaluation &10&577&59&2.16--12.97\\
Duplicate handling &17&0&629&1.53--100\\
Unchanged external transfer &7&466&173&0.30--34.79\\
\bottomrule
\end{tabularx}

\end{table}

Temporal/entity-disjoint evaluation has a bound of 2.16--12.97\% among the eligible target uses represented by this design (Table~\ref{tab:rq1b-evidence-bounds}). In contrast, the upper bounds for artifact identity and duplicate handling reach 100\%. Such wide ranges mean that those reporting proportions are poorly identified; they do not justify a precise claim that a particular percentage of authors omitted the information. Unknowns include inaccessible sources, incomplete review and ambiguous or contradictory descriptions. A negative evidence code likewise does not prove that the underlying method was never used.

Two additional descriptive extractions illustrate this uncertainty. Among 7,106 record--preprocessing-operation slots, two explicitly indicate before-split fitting, 3,033 have unspecified scope, 4,016 have unknown applicability and 55 are unreviewed. These dependent slots do not estimate leakage prevalence. F1 extraction classifies one record as named-only, 81 as mixed named/unspecified, 477 as unspecified-only and 87 as having no F1 entry; these categories describe the extracted metric mentions, not each paper's primary metric. Appendix~\ref{app:search-accounting} (Table~\ref{tab:rq1b-family-sensitivity}) provides family-specific evidence bounds.

The two literature results thus play different roles. Use estimates establish why the selected families merit attention; evidence bounds delimit what can presently be said about their evaluation practices. The experiments that follow test the consequences of choices that a reader needs to recover, without assuming that unresolved reporting made any particular published result invalid.

\section{RQ2: Structural Differences After Representation Control}
\label{sec:rq2}
A common feature representation allows the same detector to process several datasets, but it does not establish that the detector encounters comparable traffic. RQ2 examines both the composition of those populations and the source information retained in their flow measurements. We begin with class support, concentration and repetition, then compare feature distributions and test whether a learned classifier can distinguish the datasets. Tables and figures abbreviate them as CSE, ToN and UNSW.

\subsection{Traffic Composition and Concentration}
\label{sec:rq2-structure}
Table~\ref{tab:rq2-structure} shows that the datasets differ in both the frequency of attacks and the number of categories a detector must distinguish. Including benign traffic, \cse has 15 native classes, whereas \ton and \unsw each have 10. Their largest-to-smallest attack-class support ratios are approximately $2{,}346\times$, $1{,}043\times$ and $271\times$, respectively. Consequently, a multiclass score on one dataset need not represent the same class coverage or degree of imbalance as the nominally equivalent score on another. This motivates examining class-specific support rather than treating a dataset's overall size as a measure of evaluation coverage.

\begin{table}[!htbp]
\centering
\small
\caption{\small Structural properties of the NF-v3 artifacts. Temporal bins are 24-hour intervals anchored at each dataset's minimum valid start time. Projection collisions are measured after removing IP addresses, ports, and absolute start/end timestamps; they are distinct from exact redundancy and from the 35-feature predictive view.}

\label{tab:rq2-structure}
\setlength{\tabcolsep}{3pt}
\tabcolsep=0.05cm
\scalebox{0.99}{
\begin{tabular}{lrrrrrr}
\toprule
\textbf{Dataset} & \textbf{Records} & \textbf{Attack} & \textbf{Top 10} & \textbf{Busiest} & \textbf{Exact} & \textbf{Projection} \\
        &         & {\bf (\%)}   & {\bf sources (\%) }& {\bf 24 h (\%)} &
        {\bf redund. (\%)} & {\bf collisions (\%)} \\
\midrule
\cse  & 20,115,529 & 12.93 & 8.17  & 13.66 & 3.13 & 27.87 \\
\ton  & 27,520,260 & 38.98 & 90.58 & 36.25 & 6.60 & 78.61 \\
\unsw &  2,365,424 &  5.40 & 93.22 & 49.05 & 0.63 & 47.96 \\
\bottomrule
\end{tabular}
}

\end{table}

The traffic is also concentrated around different sets of communicating entities. The ten most frequent source hosts account for 8.17\% of CSE traffic but over 90\% of both ToN and UNSW. The most frequent destination ports are 53, 80 and 21, respectively; the ten dominant ports account for 90.76\%, 47.78\% and 66.37\% of rows. A large row count can therefore contain many observations associated with a small set of endpoints or communication patterns. This does not make those observations invalid, but it limits what a row-wise holdout alone establishes about performance on different entities. The pair-disjoint comparison in RQ3 examines one such boundary explicitly.

Temporal concentration creates a related distinction between withholding rows and withholding traffic periods. Valid timestamp spans cover 16.32 days in CSE, 6.03 in ToN and 27.03 in UNSW, yet their busiest dataset-relative 24-hour bins contain 13.66\%, 36.25\% and 49.05\% of all rows. Individual attack categories are more concentrated still: every CSE Hulk observation occurs within one dataset-relative hour, as do 96.97\% of GoldenEye and 76.66\% of ToN ransomware observations. A chronological boundary can therefore change attack composition as well as observation time. We use within-dataset ordering and dataset-relative bins; these shares describe concentration within each trace, not burstiness over a common calendar interval.

Feature completeness also differs across the artifacts. Only two UNSW byte-rate fields contain missing or non-finite values: the forward field has 2.68\% missing and 2.50\% positive-infinite values, while the reverse field has 5.18\% positive-infinite values. Neither CSE nor ToN has corresponding non-finite entries, and one CSE FTP return-code field is constant. These differences motivate an explicit feature view and fitting scope: the two byte-rate fields are excluded from the primary 35-feature detector view, while non-finite values in the 48-feature modelling view are treated as missing. This keeps feature availability from becoming an undocumented difference between comparisons.

\paragraph{Repetition and projection collisions.}
Repeated rows and repeated model inputs are not necessarily the same phenomenon. To distinguish them, let $N$ be the number of rows and $G$ the number of distinct feature signatures. If group $g$ contains $n_g$ rows, the fraction of rows in excess of one representative per signature is
\[
 R_{\mathrm{red}}=\frac{\sum_g(n_g-1)}{N}=\frac{N-G}{N}.
\]
Equality over all 53 input features gives redundancy of 3.13\% in CSE, 6.60\% in ToN and 0.63\% in UNSW. These values describe repetition at the resolution of the complete feature record.

When IP addresses, ports and absolute timestamps are removed, the corresponding fractions rise to 27.87\%, 78.61\% and 47.96\%. Distinct records can thus become indistinguishable after some fields are discarded: two flows that differ in their endpoints or times may retain the same reduced measurements. We call these \emph{projection collisions}. This 47-feature diagnostic is separate from the 35-feature predictive view, but illustrates why removing complete-record duplicates cannot guarantee unique model inputs. It also explains the different controls used in this study: RQ3 tests full-record duplicate removal, whereas source classification keeps identical predictive vectors in one partition.

The label attached to an identical feature pattern can matter as well. In CSE, 440 distinct 53-feature patterns, covering 880 rows, each have two native attack labels, although none has conflicting binary labels. A deterministic classifier using only those features cannot distinguish the two native labels for the same input. The observation therefore identifies a local ambiguity in the represented multiclass task, rather than proving that the underlying events or their labels are erroneous. Collapsing the task to benign/attack removes this particular ambiguity, which is one reason binary and native-multiclass scores answer different questions.

\subsection{Feature Distribution Differences}
\label{sec:rq2-divergence}
Composition summaries identify where datasets differ, but not how those differences appear in the input variables. We compare each feature separately using base-2 Jensen--Shannon divergence (JSD)~\cite{lin1991jsd}:
\[
\begin{aligned}
 M &= \tfrac{1}{2}(P+Q),\\
 \mathrm{JSD}(P,Q)&=\tfrac{1}{2}\mathrm{KL}(P\|M)+\tfrac{1}{2}\mathrm{KL}(Q\|M).
\end{aligned}
\]
Here, $P$ and $Q$ are the empirical distributions of one feature in two datasets, $M$ is their equally weighted mixture, and $\mathrm{KL}$ denotes Kullback--Leibler divergence. Zero-probability terms contribute zero. JSD lies in $[0,1]$, with larger values indicating greater separation. The analysis covers 48 features after excluding raw IP addresses, absolute start/end timestamps and DNS transaction ID; it is not a joint multivariate divergence.

For the 37 numerical features, we construct common approximate-quantile bins at 5\% increments from pooled rows, weighted by natural dataset size. Repeated edges leave 5--20 bins for finite nonzero values. Missing, non-finite and zero values form separate states and are excluded from quantile construction. The 11 categorical protocol/port/flag/code fields use the union of recorded values after text casting, without smoothing. The same bins and categories are used for every dataset pair and traffic slice so that the contrasts refer to a common discretisation.

Table~\ref{tab:rq2-jsd-aggregate} summarises the 48 marginal divergences by their median and quartiles. Benign-only medians range from 0.236 for CSE--ToN to 0.521 for ToN--UNSW. Thus, distribution differences extend beyond attack-category mixtures: even traffic carrying the same benign label occupies different feature distributions. A detector transferred between these datasets encounters a changed benign population as well as potentially different attacks.

\begin{table}[!htbp]
\centering
\small

\caption{\small Pairwise JSD: median $[Q_1,Q_3]$ across 48 pre-specified
features. Quartiles use linear interpolation. These are post-hoc
descriptive summaries, not uncertainty intervals.}

\label{tab:rq2-jsd-aggregate}
\setlength{\tabcolsep}{3pt}
\begin{tabular}{lccc}
\toprule
\textbf{Pair} & \textbf{All traffic} & \textbf{Benign only} & \textbf{Attack only} \\
\midrule
CSE--ToN &
0.177 [0.049,0.342] &
0.236 [0.092,0.414] &
0.214 [0.042,0.356] \\
CSE--UNSW &
0.323 [0.216,0.463] &
0.387 [0.263,0.504] &
0.432 [0.318,0.690] \\
ToN--UNSW &
0.409 [0.164,0.547] &
0.521 [0.245,0.674] &
0.346 [0.176,0.458] \\
\bottomrule
\end{tabular}

\end{table}

The separation is particularly pronounced for some interpretable measurements. For benign traffic, minimum-TTL JSD is 0.9161 for CSE--UNSW and 0.9327 for ToN--UNSW; maximum-TTL JSD is 0.9150 and 0.9326. These values, close to the upper end of the divergence scale, indicate substantially different recorded TTL distributions. Destination-port JSD of 0.6696 for benign CSE--ToN traffic also reveals a distinct mix of communications. TTL is retained in the primary predictor view, whereas destination port is used only in the broader distribution analysis. The contrast therefore concerns both the population context and at least some inputs actually available to the detectors. It does not identify which feature causes a detection error; it motivates the combined-feature test below and the direct transfer analysis in RQ4.

\subsection{Dataset-Source Identifiability}
\label{sec:rq2-fingerprint}
Marginal differences need not be large enough, or combine consistently enough, to identify the source of an individual flow. Source classification tests that stronger property using the protocol in Section~\ref{sec:method-source}. The prediction target is dataset origin. Equal source counts prevent a majority-source shortcut, removing raw identifiers prevents direct identification from an address, and grouping identical predictive vectors prevents exact-vector reuse across partitions. The benign-only condition further removes differences in attack composition as an explanation. This is a diagnostic of domain distinguishability, not an intrusion-detection ablation.

RF identifies the source with Macro-F1 $0.9844\pm0.0069$ on all traffic and $0.9953\pm0.0001$ on benign traffic alone (Table~\ref{tab:rq2-fingerprint}); LR reaches 0.8034 and 0.8226. The benign-only result is informative because all three populations share the same security label, yet their flow measurements retain highly distinguishable source structure. It establishes the magnitude and model-accessibility of the differences, rather than merely observing that the datasets were collected in different environments.

\begin{table}[!htbp]
\centering
\small

\caption{\small Dataset-source classification Macro-F1 with equal numbers of flows from each source. RF values are the mean $\pm$ sample SD across three pre-specified seeds. The 48-feature RF results assess sensitivity to representation.}

\label{tab:rq2-fingerprint}
\setlength{\tabcolsep}{3pt}
\begin{tabular}{lccc}
\toprule
\textbf{Traffic} & \textbf{35-LR} & \textbf{35-RF} & \textbf{48-RF} \\
\midrule
All &
0.8034 & $0.9844\pm0.0069$ & $0.9158\pm0.0002$ \\
Benign only &
0.8226 & $0.9953\pm0.0001$ & $0.8606\pm0.0128$ \\
\bottomrule
\end{tabular}

\end{table}

Source identification is also possible in the 48-feature RF view, although its scores are lower than in the primary 35-feature view. Adding features therefore does not necessarily improve this diagnostic under the tested configuration. Nor should the source-classification ranking be interpreted as a ranking of feature sets for intrusion detection: predicting origin and predicting malicious activity are different tasks.

\paragraph{Interpretation.}
The source-classification result rules out an explanation based solely on differing attack mixtures and shows that a shared feature schema does not remove source information from benign observations. A detector can therefore face a changed benign input distribution even when the feature names and binary labels are unchanged. Whether that change produces false alarms or is irrelevant to a particular decision rule must be measured, not inferred from source-classification accuracy. This motivates the next two analyses: RQ3 tests sensitivity to population and task construction within a dataset, while RQ4 measures the errors made when a complete source-trained detector crosses the dataset boundary.

\section{RQ3: Sensitivity to Benchmark Construction}
\label{sec:rq3}

RQ2 shows that a common representation leaves differences in the populations available to a detector. RQ3 examines their consequences within each dataset by separating changes to the data from changes to the learning and decision procedure. Fixed-configuration comparisons establish how partitioning and evaluation prevalence affect scores; class-support and error analyses explain what those scores represent. Validation-selected configurations and thresholds test the stability of the resulting model order. Multiclass comparisons then examine a different source of sensitivity: changing which attack distinctions the detector is asked to make.

\subsection{Partitioning Can Reverse Detector Rankings}
\label{sec:rq3-splits}

\begin{figure}[!htb]
\centering
\includegraphics[width=0.49\linewidth]{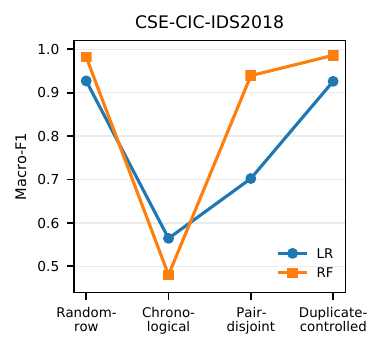}\hfill
\includegraphics[width=0.49\linewidth]{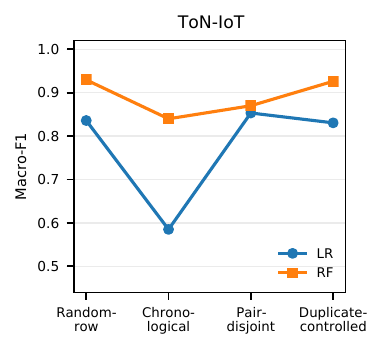}\par
\includegraphics[width=0.49\linewidth]{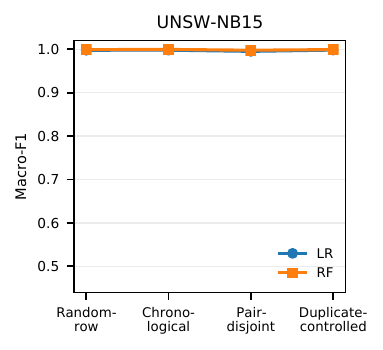}

\caption{Binary Macro-F1 under four benchmark constructions, shown
on a common scale. RF values are seed means. Chronological evaluation
reverses LR/RF ordering on CSE, while UNSW changes little.
Table~\ref{tab:rq3-binary} reports values and RF sample SDs.}
\Description{Three panels compare Logistic Regression and Random Forest
Macro-F1 under random-row, chronological, pair-disjoint, and
duplicate-controlled evaluation for CSE-CIC-IDS2018, ToN-IoT, and
UNSW-NB15. Chronological evaluation reverses the ranking on CSE;
UNSW results remain nearly unchanged.}
\label{fig:rq3-split}

\end{figure}

Figure~\ref{fig:rq3-split} and Table~\ref{tab:rq3-binary} compare four
partitioning conditions under fixed binary tasks and model
configurations. The conditions separate different dependencies;
they do not form an ordered scale of difficulty.

On \cse, RF leads under random-row evaluation, with Macro-F1 0.9821
versus 0.9271 for LR. Chronological evaluation reverses this ranking:
LR reaches 0.5643 and RF 0.4801. The reductions are 0.3628 and 0.5020,
respectively, and the reversal holds across all three RF seeds.

The reversal also persists on balanced test subsets. Random-row
Macro-F1 is 0.8996 for LR and $0.9708\pm0.00004$ for RF, compared
with 0.4312 and $0.3335\pm0.00006$ chronologically. Equalising the
benign/attack ratio therefore does not remove the reversal, although
other differences between the temporal populations remain.

The effect varies across datasets. Random-row minus chronological
Macro-F1 is 0.2509 for LR and 0.0897 for RF on \ton, but approximately
zero for both models on \unsw. Pair-disjoint evaluation is similarly
variable: random-row minus pair-disjoint differences are 0.2249
(LR) and 0.0428 (RF) on \cse, compared with $-0.0174$ and 0.0596
on \ton. Thus, changing the split can affect models differently,
and need not reduce every score.

\paragraph{Attack composition across the temporal boundary.}
The chronological tests differ from training in the attack categories they contain (Table~\ref{tab:postreview-native-overlap}). Every selected CSE test attack has a native label absent from training: Bot accounts for 3,050 observations and \texttt{Infilteration} for 1,565, retaining the source spelling. Validation contains 1,246 Infilteration observations but no Bot observations. Similarly, all 32,951 ToN test attacks belong to training-absent categories: Backdoor, mitm, ransomware and xss. Only xss occurs in validation. In contrast, all nine native attack labels in the UNSW chronological test also occur in training. None of the random-row tests contains a native attack label absent from its training partition; Appendix~\ref{app:postreview-support}, including Table~\ref{tab:postreview-support-ton}, gives the complete class supports.

This pattern provides a plausible contributor to the different chronology outcomes. CSE and ToN require binary detectors to recognise attack categories not represented in their selected training data, whereas UNSW retains native-category coverage. The contrast is consistent with population composition influencing the score, but does not isolate that influence from changes in features, prevalence or time. ToN RF's chronological Macro-F1 of 0.8398 also shows that native-label separation is not sufficient to predict failure. The relevant question is how the learned decision rule responds to the changed population, which the error and operating-point analyses below examine.

\begin{table}[!htbp]
\centering\small
\caption{Native-class coverage in the selected chronological populations.
The first three columns count native attack labels present in TRAIN, TEST,
and both. The final two columns give the percentage of TEST attacks whose native
label is absent from TRAIN, or from both TRAIN and VALIDATION. These are label-coverage
measurements, not zero-day detection results.}
\label{tab:postreview-native-overlap}
\setlength{\tabcolsep}{3pt}
\begin{tabular}{@{}lrrrrr@{}}
\toprule
 & \multicolumn{3}{c}{Attack-label counts} & \multicolumn{2}{c}{TEST attacks (\%)}\\
Dataset & TRAIN & TEST & Shared & No TRAIN & No TRAIN/VAL\\
\midrule
CSE & 12 & 2 & 0 & 100.00 & 66.09 \\
ToN & 4 & 4 & 0 & 100.00 & 7.15 \\
UNSW & 9 & 9 & 9 & 0.00 & 0.00 \\
\bottomrule
\end{tabular}
\end{table}

The duplicate-control comparison changes binary Macro-F1 by at most 0.0054, much less than the CSE chronology contrast. Thus, simply removing exact 53-feature/native-label repetitions from the random-row construction does not reproduce the large temporal change. Attack-composition shift is one plausible contributor, and sensitivity to the 0.5 operating point is examined in Section~\ref{sec:rq3-postreview-tuning}. The duplicate result is narrower: it concerns one equality definition and does not rule out near-duplicates, reduced-view collisions or other dependence.

The supplementary Transformer shows the same qualitative dataset
dependence (Table~\ref{tab:transformer-rq3}). On \cse, Macro-F1 falls
from $0.9799\pm0.0003$ to $0.5660\pm0.0050$, giving a paired
random-row minus chronological difference of
$0.4139\pm0.0053$. The corresponding \unsw difference is
$-0.00035\pm0.00028$. Target rows match the primary RQ3 conditions,
but preprocessing and flow context differ. Because prevalence and
context-length distributions also vary, this comparison does not
isolate chronology or architecture.

\subsection{Prevalence and the Meaning of a Binary Score}
\label{sec:rq3-prevalence}

To measure sensitivity to test composition, we evaluate each fitted
binary detector on its natural test population and a nested subset
with equal benign and attack support. Preprocessing, model parameters,
and the 0.5 threshold remain fixed.

For chronological \cse evaluation, balanced-minus-natural Macro-F1
is $-0.1331$ for LR and $-0.1466\pm0.00002$ for RF. Under random-row
evaluation, the differences are $-0.0275$ and
$-0.0113\pm0.00005$. Natural attack prevalence itself varies across
splits: 12.89\%, 7.69\%, and 5.22\% for random-row, chronological,
and pair-disjoint \cse evaluation, respectively; \ton ranges from
37.35\% to 54.92\%. The larger change on chronological CSE shows why prevalence belongs in the description of a score: two reports can evaluate the same detector yet weight its benign and attack errors differently through their selected populations. Balancing makes this dependence visible, but does not make the resulting subset representative of a particular deployment.

\paragraph{Decision errors and a constant-prediction reference.}
For chronological CSE, RF detects one of 4,615 attacks in each seed, whereas LR
detects 446. An always-benign classifier detects no attacks but achieves Macro-F1
\[
 M_{\mathrm{benign}}=\frac{1-p}{2-p},
\]
where $p$ is the test attack fraction and both binary classes remain in the
average. The benign-class F1 is $2(1-p)/(2-p)$ and the attack-class F1 is zero.
At CSE's chronological prevalence, this reference is 0.480002, almost identical
to the RF mean of 0.480090 (Table~\ref{tab:postreview-cse-operating}).
LR's higher Macro-F1 of 0.564306 still accompanies attack recall of only 9.66\%.
Relative rank is therefore not evidence of adequate attack detection.

For CSE RF, the apparently favourable false-positive rate accompanies predictions that are almost always benign: few false alarms are obtained at the cost of missing almost every attack. ToN LR exhibits a different change, with false-positive rate rising from 0.0493 under random-row evaluation to 0.0968 chronologically. Here, a larger share of benign traffic is incorrectly flagged. Macro-F1 combines class-specific performance into one number, so its decline alone does not tell the reader whether the main problem is missed attacks, false alarms or both. Reporting attack recall and the benign error denominator distinguishes these operationally different outcomes.

\paragraph{Decision performance versus score ordering.}
Table~\ref{tab:postreview-cse-operating} also shows that the fixed-configuration RF has higher attack PR-AUC than LR despite lower Macro-F1 at threshold 0.5. PR-AUC summarises performance as the decision threshold varies, whereas Macro-F1 here describes one operating point. Their different ordering suggests that the fixed threshold may leave useful distinctions in the scores unexploited; it does not establish an acceptable false-alarm trade-off at another threshold. Section~\ref{sec:rq3-postreview-tuning} evaluates a specified validation-based selection procedure, using each selected model's identical test scores for both decision policies.

\begin{table}[!htbp]
\centering\small
\caption{Fixed-configuration CSE chronological results at threshold
0.5, with attack PR-AUC and a constant-prediction reference. RF entries are means over three seeds; PR-AUC
sample SD is 0.011087. Recall and FPR are percentages. The constant reference
uses the same 55,385 benign and 4,615 attack supports; no ranking metric is
assigned to it.}
\label{tab:postreview-cse-operating}
\setlength{\tabcolsep}{4pt}
\begin{tabular}{@{}lrrrr@{}}
\toprule
System & Macro-F1 & Attack recall (\%) & FPR (\%) & Attack PR-AUC\\
\midrule
Always benign & 0.480002 & 0.0000 & 0.0000 & --\\
LR & 0.564306 & 9.6641 & 0.4875 & 0.129042\\
RF & 0.480090 & 0.0217 & 0.0524 & 0.323919\\
\bottomrule
\end{tabular}
\end{table}

\FloatBarrier
\subsection{Validation-Selected Configurations and Thresholds}
\label{sec:rq3-postreview-tuning}
Holding model settings fixed makes benchmark-construction effects easier to compare, but leaves open whether a reasonable selection procedure changes the conclusion. Table~\ref{tab:postreview-tuning32} addresses that question using the bounded validation search in Section~\ref{sec:method-postreview-tuning}. P0 applies threshold 0.5, while P1 selects a threshold using the model's own validation scores. Because both policies use the same selected model and test scores, their contrast isolates the effect of the decision rule within that fitted system. Model-selection details and individual thresholds are provided in Appendix~\ref{app:postreview-tuning}.

\begin{table}[!htbp]
\centering\small
\caption{Validation-selected configurations on the same memberships used for the fixed-setting comparisons. Entries are binary Macro-F1. P0 uses threshold 0.5; P1 uses each model's validation-selected threshold. RF values are mean $\pm$ sample SD across three seeds, rounded to five decimals; LR is deterministic. Table~\ref{tab:rq3-binary} reports the fixed-setting comparison.}
\label{tab:postreview-tuning32}
\setlength{\tabcolsep}{3pt}
\begin{tabular}{@{}llrrrr@{}}
\toprule
Dataset & Split & LR P0 & RF P0 & LR P1 & RF P1\\
\midrule
CSE & Random & 0.93109 & $0.98202\pm0.00005$ & 0.93181 & $0.98237\pm0.00014$\\
CSE & Chrono. & 0.56562 & $0.48007\pm0.00000$ & 0.56556 & $0.56997\pm0.00192$\\
UNSW & Random & 0.99791 & $0.99925\pm0.00000$ & 0.99757 & $0.99930\pm0.00005$\\
UNSW & Chrono. & 0.99805 & $0.99909\pm0.00030$ & 0.99810 & $0.99919\pm0.00012$\\
\bottomrule
\end{tabular}
\end{table}

\paragraph{The ordering depends on the decision policy.}
Validation-based configuration selection alone does not remove the CSE reversal at P0: RF leads on the random-row partition but trails LR chronologically. Threshold selection changes that conclusion. Under P1, RF has the higher chronological Macro-F1 in all three seeds, although its mean advantage is only 0.004417. Since P0 and P1 differ only in how each selected model's scores become decisions, the change in ordering cannot be attributed to a different test population or another fitted representation. It shows that a detector comparison includes the operating-point selection procedure, not just the algorithm name. The small advantage on this population does not establish general superiority of the RF family.

\paragraph{The gain is concentrated in one attack category.}
Lower RF thresholds increase chronological CSE attack detections from one per seed to 456--470 of 4,615; LR detects 448 under either policy. Yet every selected model under both policies misses all 3,050 Bot attacks. All detected attacks carry the Infilteration label, which occurs in validation but not training. Thus, the aggregate improvement reflects a partial recovery within one category, rather than detection across the test attack population. This is consistent with category-dependent score behaviour, but does not prove that validation exposure caused the difference. Native-class support and errors are needed to distinguish that limited gain from a broad claim about training-absent attacks.

The gain also entails different false-alarm costs. RF produces 49--305 false positives under P1, compared with 33 per seed under P0; LR produces 226 under P1. The corresponding RF false-positive rates span 0.0885--0.5507\%, on either side of LR's 0.4081\%. A mean Macro-F1 advantage therefore does not identify a uniform error trade-off across seeds, and both model families still miss about 90\% of attacks. Table~\ref{tab:postreview-cse-native} reports each run so that detection gains can be read alongside their benign-traffic cost.

The selected RF models have attack PR-AUC $0.309962\pm0.003355$, compared with 0.129632 for LR. That ordering is compatible with RF's improvement after lowering the threshold, while the persistent missed attacks show why PR-AUC alone is not an operational guarantee. P0 and P1 have identical PR-AUC because the scores do not change; threshold selection is not probability calibration. UNSW provides an important contrast: RF remains ahead under both policies, and validation selection slightly reduces random-row LR Macro-F1. Selecting an operating point is therefore a consequential design choice, not a guarantee of improvement on a held-out population.

\subsection{Class Definitions Change the Evaluation Task}
\label{sec:rq3-taxonomy}

Binary detection treats all attacks as one class, so it cannot reveal how well a model distinguishes individual attack categories. Multiclass evaluation makes those distinctions explicit, but also makes the score depend on which classes are retained and how they are weighted. We examine that dependence using the same random-row memberships, with the full native class set and no class weighting as the reference. Classes with fewer than 100 training rows define the low-support sensitivity analysis (Table~\ref{tab:rq3-low-support}); this is a study-specific cutoff, not a universal definition of rarity. Every native test class occurs in training, although the converse is not true. The comparisons test how changing the task affects a score, not whether such small classes permit stable detection estimates.

\begin{table}[!htbp]
\centering\small
\caption{Individual low-support attack classes in the random-row
multiclass reference. The criterion is fewer than 100 selected training rows.
Full-artifact support distinguishes rarity in the underlying NF-v3 artifact
from the selected training/validation/test supports. Counts describe the selected populations before class aggregation or removal.}
\label{tab:rq3-low-support}
\setlength{\tabcolsep}{3pt}
\begin{tabular}{@{}llrrrr@{}}
\toprule
Dataset & Native attack class & Full artifact & Train & Val. & Test\\
\midrule
CSE & LOIC-UDP DDoS & 3,450 & 34 & 17 & 11\\
CSE & Web brute force & 1,618 & 11 & 2 & 7\\
CSE & XSS brute force & 480 & 3 & 2 & 0\\
CSE & SQL injection & 440 & 5 & 0 & 3\\
ToN & Man-in-the-middle & 6,013 & 43 & 7 & 15\\
ToN & Ransomware & 3,971 & 28 & 16 & 5\\
UNSW & Worms & 158 & 9 & 5 & 3\\
\bottomrule
\end{tabular}
\end{table}

Accuracy and Macro-F1 expose different aspects of the native task. For CSE, RF achieves accuracy 0.9866 but Macro-F1 0.6707; the corresponding values are 0.9295 and 0.7969 for ToN, and 0.9838 and 0.4643 for UNSW. Accuracy weights each observation equally, so frequent classes can dominate it. Macro-F1 instead gives each retained class equal weight, making poor class-specific precision or recall consequential even when few rows are affected. The gap shows that high accuracy is not evidence of uniformly strong performance across classes. It does not by itself identify every poorly detected class: support and per-class results are needed, particularly where only a handful of test observations makes the estimate unstable or where a retained class has no test support.

\begin{figure}[!htb]
\centering
\includegraphics[width=0.83\linewidth]
{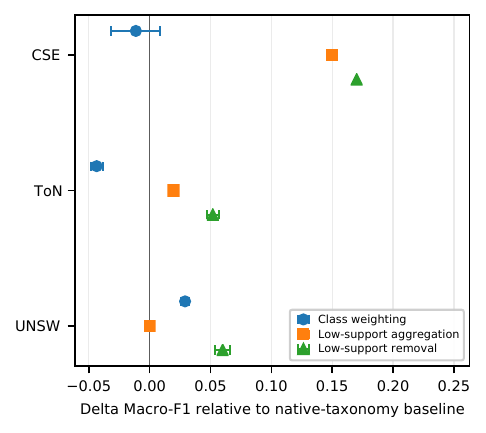}
\caption{RF Macro-F1 changes relative to the full native taxonomy
without class weighting. Markers distinguish weighting, aggregation
or relabelling, and removal. Bars show sample SDs of matched-seed
differences. UNSW aggregation only renames one class and leaves
Macro-F1 unchanged.}
\Description{Marker plot of Random Forest Macro-F1 changes under
class weighting, low-support aggregation or relabelling, and
low-support removal for CSE, ToN, and UNSW. Error bars show
matched-seed standard deviations.}
\label{fig:rq3-multiclass}

\end{figure}

\paragraph{Class weighting.} Weighting changes RF Macro-F1 by $-0.0113$ on \cse, $-0.0435$ on
\ton, and $+0.0291$ on \unsw (Table~\ref{tab:rq3-multiclass}). On \cse, it improves balanced accuracy
by 0.0811 while reducing MCC by 0.2999 and accuracy by 0.1196.
The conflicting metric changes show that weighting redistributes errors rather than simply improving the detector: giving more emphasis to underrepresented classes can improve class-balanced recall while worsening other aspects of the prediction. Whether that trade-off is useful depends on the stated evaluation objective as well as the dataset. The largest matched-seed SD in
Figure~\ref{fig:rq3-multiclass} is 0.0202. Weighted LR training runs on
\cse and \unsw that fail to converge within the 1,000-iteration optimiser limit
are excluded.

\paragraph{Class aggregation.} Merging the four low-support \cse attack classes reduces the
taxonomy from 15 to 12 classes without changing the evaluated
rows, increasing RF Macro-F1 by 0.1496. Merging the two \ton
classes reduces the count from 10 to 9 and increases Macro-F1
by 0.0196. For \unsw, the single low-support class is merely
renamed; neither the class count nor Macro-F1 changes. For CSE and ToN, aggregation removes distinctions that the native task required the detector to make. The resulting gain therefore belongs to a coarser classification task, not an improvement at identifying the previously separate categories.

\paragraph{Class removal.} Removing the selected classes excludes only 21 \cse, 20 \ton,
and three \unsw test rows, yet increases RF Macro-F1 by 0.1701,
0.0519, and 0.0600, respectively. Small classes receive the same
weight in Macro-F1 as common classes, so removing few observations
can substantially change the score. These increases do not
demonstrate better detection on the original task: removal changes
the training population, fitted model, test population, and
evaluated class set.

\subsection{Class Coverage and Binary Target Formulation}
\label{sec:rq3-coverage}

Part of the taxonomy sensitivity arises from test-class coverage.
One \cse XSS class appears in training but not in the random-row
test set, contributing zero to fixed-label Macro-F1. A post-hoc
summary restricted to classes observed in test raises the reference
RF score from 0.6707 to 0.7186 without refitting. Under this summary,
aggregation and removal still yield increases of 0.1017 and 0.1222,
compared with the primary increases of 0.1496 and 0.1701.
Absent-class treatment therefore explains only part of the
reported differences. Model ordering remains unchanged where
both model families are evaluable.

Finally, we compare direct binary training with native-multiclass
training whose predictions are collapsed to benign/attack at
evaluation. Both use the same random-row memberships and
35 predictors; their training targets differ. Defining the contrast
as direct binary minus collapsed multiclass Macro-F1, \cse LR
changes by $-0.0435$, whereas RF changes by
$+0.0002\pm0.00010$. Differences on the other datasets are smaller
or negligible. A ``binary NIDS'' score can therefore depend on
whether binary detection was the training task or only the
evaluation view.

\begin{table}[!htbp]
\centering
\footnotesize
\caption{Binary Macro-F1 under four benchmark constructions. Logistic Regression is deterministic under the specified configuration. Random-Forest cells report seed mean with sample SD in parentheses over three pre-specified seeds; SDs are rounded to the displayed precision. CSE, ToN, and UNSW abbreviate CSE-CIC-IDS2018, ToN-IoT, and UNSW-NB15.}
\label{tab:rq3-binary}

\setlength{\tabcolsep}{3.2pt}
\begin{tabular}{llrrrr}
\toprule
Dataset & Model & Random-row & Chronological & Pair-disjoint & \shortstack{Duplicate-\\controlled} \\
\midrule
CSE & LR & 0.9271 & 0.5643 & 0.7022 & 0.9261 \\
CSE & RF & 0.9821 (0.00002) & 0.4801 (0.00003) & 0.9393 (0.00007) & 0.9861 (0.00010) \\
\midrule
ToN & LR & 0.8359 & 0.5850 & 0.8532 & 0.8305 \\
ToN & RF & 0.9295 (0.00011) & 0.8398 (0.00246) & 0.8700 (0.00010) & 0.9263 (0.00006) \\
\midrule
UNSW & LR & 0.9979 & 0.9981 & 0.9953 & 0.9983 \\
UNSW & RF & 0.9992 (0.00000) & 0.9996 (0.00000) & 0.9979 (0.00060) & 0.9993 (0.00000) \\
\bottomrule
\end{tabular}

\end{table}

\begin{table}[!htbp]
\centering
\small
\caption{Random-Forest native-multiclass Macro-F1 sensitivity. Cells report
seed means; deltas are relative to the full native taxonomy without class
weighting.}
\label{tab:rq3-multiclass}

\setlength{\tabcolsep}{2.4pt}
\begin{tabular}{lrrrr}
\toprule
Dataset & Native & Weight $\Delta$ & Aggregate/relabel $\Delta$ & Remove $\Delta$ \\
\midrule
CSE  & 0.6707 & $-0.0113$ & $+0.1496$ & $+0.1701$ \\
ToN  & 0.7969 & $-0.0435$ & $+0.0196$ & $+0.0519$ \\
UNSW & 0.4643 & $+0.0291$ & $0.0000$ & $+0.0600$ \\
\bottomrule
\end{tabular}

\end{table}

\paragraph{Interpretation.}
The CSE results show why model ranking must be interpreted together with the evaluation population and decision rule. Chronological separation changes the native attack coverage; under the same temporal test, validation-selected thresholds change which model ranks first without making detection effective across the attack categories. A ranking statement is therefore incomplete unless the reader can identify both the population on which it holds and the operating policy used to obtain it.

The multiclass comparisons expose a different issue: a score can increase because the task no longer asks the detector to distinguish or detect the same classes. Even removing only a few observations can change Macro-F1 substantially when their classes otherwise receive equal weight. These are not interchangeable ways of making a benchmark ``harder'' or ``easier''. They change different parts of the scientific comparison, which must be disclosed before an improvement can be attributed to the detector. RQ4 holds the source-trained system unchanged and examines what happens when the population changes across the dataset boundary.

\section{RQ4: Cross-Network Generalisation}
\label{sec:rq4}

The within-dataset comparisons change how one benchmark is partitioned or scored. RQ4 instead moves the complete trained system to a different dataset and asks how much detection performance remains. The task is benign/attack classification, and Macro-F1 averages those two class-specific scores. The feature representation and threshold 0.5 are predefined; learned preprocessing and model parameters use source data only, without target fitting,
calibration, selection, or fine-tuning. All primary LR/RF source models use the same 60{,}000 test rows for a given target. Attack prevalence is 12.18\% for \cse, 50.95\% for \ton, and 6.30\% for \unsw. Within-target comparisons share a population; across-target comparisons do not.

\subsection{High In-Domain Performance Does Not Guarantee Transfer}
\label{sec:rq4-matrix}

\begin{figure}[!htb]
\centering

\includegraphics[width=0.49\linewidth]{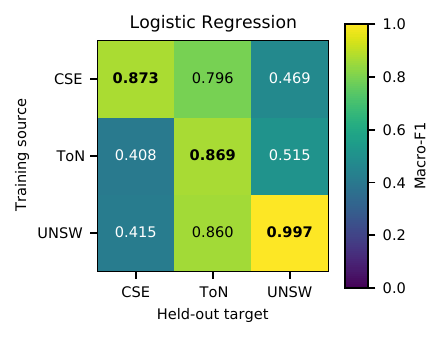}\hfill
\includegraphics[width=0.49\linewidth]{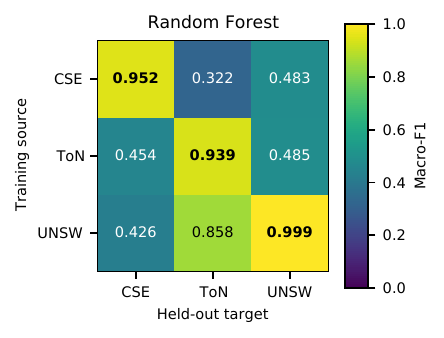}

\caption{Binary Macro-F1 for unchanged source-to-target transfer, shown
separately for Logistic Regression and Random Forest on an identical 0--1 scale. Rows are training sources and columns are held-out targets; bold diagonal values are within-dataset references. Off-diagonal cells apply the source-fitted system unchanged to another dataset. CSE, ToN, and UNSW abbreviate CSE-CIC-IDS2018, ToN-IoT, and UNSW-NB15. RF seed SDs are reported in Table~\ref{tab:rq4-transfer}.}
\Description{Two three-by-three heatmaps show source-to-target Macro-F1 for Logistic Regression and Random Forest. Diagonal cells are within-dataset references and off-diagonal cells show unchanged cross-network transfer.}
\label{fig:rq4-transfer}

\end{figure}

Does the model that leads within a dataset also lead when transferred? RF has higher Macro-F1 than LR on all three within-dataset references
(Figure~\ref{fig:rq4-transfer}; Table~\ref{tab:rq4-transfer}). Those scores range from 0.9391 to 0.9995 for RF and from 0.8690 to 0.9966 for LR. Across the six external directions, however, each model has the higher point estimate in three. Thus the model that leads on each within-dataset reference does not consistently lead after transfer.

To distinguish loss relative to the source benchmark from performance relative to a target-trained reference, let $M_{s,t}$ denote Macro-F1 for a system fitted on source $s$ and evaluated on target $t$. The \emph{source-retention} and \emph{target-reference} gaps are, respectively,
\[
 G_{\mathrm{src}}(s,t)=M_{s,s}-M_{s,t},\qquad
 G_{\mathrm{tgt}}(s,t)=M_{t,t}-M_{s,t}.
\] The first contrasts the source model's native and external performance; the second compares transfer with a target-trained reference on identical target rows. RF gap SDs summarize matched seedwise differences.

CSE-to-ToN makes the change concrete. The CSE-trained RF scores 0.9524 on its source dataset but only 0.3218 on ToN, whereas the CSE-trained LR reaches 0.7962 on that same target population. For RF, the source-retention gap is $0.6306\pm0.0055$ and the target-reference gap is $0.6173\pm0.0056$. Thus the loss is large relative both to the model's source performance and to a target-trained reference. The source benchmark's Macro-F1 ranking therefore reverses on this target.

\subsection{Transfer Is Directional and Failure Modes Differ}
\label{sec:rq4-asymmetry}

The reciprocal ToN/UNSW pair exposes transfer directionality. Transfer from UNSW to ToN retains Macro-F1 0.8601 for LR and
$0.8577\pm0.0014$ for RF, with target-reference gaps of only 0.0089 and
$0.0814\pm0.0013$. In the reverse ToN-to-UNSW direction, Macro-F1 falls to
0.5146 and $0.4855\pm0.0019$, with target-reference gaps of 0.4820 and
$0.5140\pm0.0019$. These target-reference gaps show that the directional difference persists when
each transfer is compared with a model trained for its own target. They do not
make the two target populations interchangeable.

Transfers into CSE also score poorly: ToN-trained LR/RF reach
0.4078/$0.4541\pm0.0046$, and UNSW-trained LR/RF reach
0.4151/$0.4256\pm0.0023$. These are model--source--target observations,
not rankings of intrinsic dataset difficulty; traffic composition,
prevalence and conditional distributions differ.

A poor transfer score also leaves open what the detector gets wrong. In
CSE-to-UNSW transfer, RF misses every test attack at the fixed 0.5 threshold for all three seeds, despite Macro-F1 $0.4830\pm0.0006$; attack PR-AUC is $0.0498\pm0.0036$. UNSW-to-CSE exposes another failure mode: FPR/FAR reaches 0.5938 for LR and $0.5924\pm0.0035$ for RF, meaning that a large fraction of benign flows is flagged. Across all six external directions, attack recall spans 0.1027--0.8750 for LR and 0--0.8587 for RF. Aggregate degradation must therefore be read alongside class-specific errors, rather than interpreted as a uniform loss of accuracy. Using the target-specific attack prevalence to calculate the same always-benign
reference, seven of the twelve external LR/RF mean Macro-F1 comparisons fall
below it (Appendix~\ref{app:postreview-support},
Table~\ref{tab:postreview-transfer-references}). This is a metric-specific
comparison, not operational dominance: the constant predictor detects no attacks,
whereas a low-scoring detector may detect attacks while generating excessive
false alarms. PR-AUC complements the fixed-threshold results, but remains prevalence-dependent~\cite{saito2015pr}; we compare it across source models on the same target, not as a population-independent ranking of target datasets.

The supplementary sequence-based analysis evaluates CSE-to-ToN, ToN-to-UNSW, and UNSW-to-ToN, together with the three within-source references
(Table~\ref{tab:transformer-transfer}). All three transfers score below their source references, and UNSW-to-ToN again exceeds the reverse direction. Sequence construction uses a separate target population. These results extend the directional observation to a sequence-based system, while differences in preprocessing, context, and target rows prevent attribution to architecture alone.

\subsection{Pooling Sources Does Not Consistently Improve Transfer}
\label{sec:rq4-lodo}

Can broader source coverage mitigate this shift? Pooled LODO training uses two source datasets and tests the third unchanged, excluding the target from all learned stages (Table~\ref{tab:rq4-lodo}). 

The pooled scores differ across held-out targets and detector families. For CSE, pooled LR/RF reach 0.4164/$0.4645\pm0.0167$, above both individual sources. For UNSW, they
reach 0.3606/$0.4841\pm0.0004$: LR is below both individual-source results, while RF lies between them.
For ToN, they reach 0.3309/$0.3291\pm0.0057$: LR falls below both
sources, RF beats CSE-only but trails UNSW-only. Seed SDs measure
algorithmic, not independent-network, variation. Pooling doubles training rows from 180{,}000 to 360{,}000 and changes domain composition. Without a matched-size control, we cannot attribute the CSE increase to domain diversity rather than sample size. The descriptive conclusion is that this joint change does not uniformly improve transfer.

\begin{table}[!htbp]
\centering
\small

\caption{Macro-F1 for unchanged source-to-target transfer. Rows denote
 training source and model; columns denote held-out target.} 

\label{tab:rq4-transfer}
\setlength{\tabcolsep}{5pt}
\begin{tabular}{llrrr}
\toprule
\textbf{Training source} &\textbf{ Model} & \textbf{CSE target} & \textbf{ToN target} & \textbf{UNSW target} \\
\midrule
CSE & LR & \textbf{0.8732} & 0.7962 & 0.4689 \\
CSE & RF & \textbf{0.9524$\pm$0.0001} & 0.3218$\pm$0.0057 & 0.4830$\pm$0.0006 \\
\midrule
ToN & LR & 0.4078 & \textbf{0.8690} & 0.5146 \\
ToN & RF & 0.4541$\pm$0.0046 & \textbf{0.9391$\pm$0.0001} & 0.4855$\pm$0.0019 \\
\midrule
UNSW & LR & 0.4151 & 0.8601 & \textbf{0.9966} \\
UNSW & RF & 0.4256$\pm$0.0023 & 0.8577$\pm$0.0014 & \textbf{0.9995$\pm$0.0000} \\
\bottomrule
\end{tabular}

\end{table}

\begin{table}[!htbp]
\centering
\small
\caption{Two-source pooled training evaluated unchanged on the held-out third dataset. Pooled LR is deterministic for each fixed training condition and is reported as a single Macro-F1 value. Pooled RF is reported as mean $\pm$ sample SD over three prespecified seeds; those SDs quantify algorithmic variation, not independent-network uncertainty.}

\label{tab:rq4-lodo}
\setlength{\tabcolsep}{5pt}
\begin{tabular}{lrr}
\toprule
\textbf{Held-out target} & \textbf{Pooled LR} & \textbf{Pooled RF} \\
\midrule
CSE  & 0.4164 & 0.4645$\pm$0.0167 \\
ToN  & 0.3309 & 0.3291$\pm$0.0057 \\
UNSW & 0.3606 & 0.4841$\pm$0.0004 \\
\bottomrule
\end{tabular}

\end{table}

\paragraph{Interpretation.} In-domain rankings need not persist under transfer, which can fail through missed attacks or benign false alarms. Pooling source domains does not consistently improve the held-out-target result. These observations make class-specific errors and target populations essential to interpretation. RQ5 connects such experimental distinctions to the evidence required for a stated claim.

\section{RQ5: Claim Scope, Interpretation and Reporting}
\label{sec:rq5}
RQ1 establishes the relevance of the selected benchmark families and the limits of recoverable evaluation evidence. RQ2--RQ4 show why the missing detail can matter: a common representation does not remove population differences, a higher rank can depend on a threshold, and a high aggregate score can conceal missed attacks. RQ5 asks what readers need to connect such a result to the claim it is meant to support. We approach this through claim-specific evaluation requirements, expert assessments and structured adjudication of selected claims.

\subsection{Different Claims Require Different Evidence}
\label{sec:rq5-rules}
The scope of a claim determines which observations would constitute relevant evidence. A score on a held-out population can support closed-set, in-domain effectiveness when that population is separated from development and the class support and metric are explicit. Extending the statement to future traffic changes the question: the evaluation must now withhold later observations. Extending it to unfamiliar hosts or sessions requires separation at those units instead. For example, our pair-disjoint condition withholds communication pairs but can retain hosts that communicate with other partners. Its result cannot be read as evidence about entirely unseen hosts. These requirements match the boundary in the claim rather than arrange protocols on one scale of quality.

Cross-network and unseen-attack claims require another distinction. Applying source-fitted preprocessing and model parameters unchanged to a target dataset tests direct transfer; retraining or adapting with target data tests a different capability. Even unchanged transfer does not establish attack novelty, because the target can contain behaviours represented during development. Evidence for unseen behaviour requires the relevant exclusion to apply to training and to any representation-learning, selection, calibration or threshold-setting stage that could use it. A historical zero-day claim additionally needs evidence about what was known at the development cutoff~\cite{ping2022openset,guo2023zeroday}. A new dataset or a small training class is not a substitute for those conditions.

Claim-specific metrics are equally important. RQ3 shows that a favourable aggregate score can coexist with a missed attack category, so a rare-attack claim needs the retained classes' test support and their individual detection results. The same principle applies to false alarms: a detector that almost always predicts benign may achieve a low false-positive rate precisely because it misses attacks. A low-alarm claim therefore needs a defensible benign population, an explicit denominator and the accompanying detection rate. Real-time feasibility concerns a different measurement again---whether the complete processing path meets the stated workload on the intended platform. Model size or training time can inform that question but cannot replace suitable inference-latency and throughput measurements. Appendix~\ref{app:claim-evidence-conditions} summarises these claim--evaluation links, consistent with established evaluation principles~\cite{pendlebury2019tesseract,cantone2024crossdataset,jin2026benchmarkshift,ping2022openset}.

\subsection{Agreement on Presence Is Not Agreement on Support}
\label{sec:rq5-concordance}
Two domain experts identified explicit claims about detection effectiveness, generalisation, robustness or deployment, using twelve predefined categories (Appendix~\ref{app:literature-sensitivity}). Each expert assessed the papers independently without access to the other's decisions. The comparison covers 517 papers, yielding $517\times12=6,204$ paired paper--category decisions. A unit therefore means one paper assessed for one category, not an individual sentence or a separate experiment.

The experts agree about claim presence in 5,213 units (84.03\%; Cohen's $\kappa=0.5544$~\cite{cohen1960kappa}), but 4,269 of these agreements are joint absences. Positive-specific agreement is 65.58\%. Among the 944 units in which both identify a claim, their alignment judgements agree in only 82 (8.69\%; $\kappa=-0.0092$). In 751 units, the first expert assigns aligned support (A2) and the second partial support (A1); A0 denotes that the required evidence is not demonstrated. Table~\ref{tab:annotation-record-concordance} reports the agreement results.
\begin{table}[!htbp]

\caption{Human-coder agreement on the presence and evidential alignment of published NIDS effectiveness, generalisation, robustness, or deployment claims across twelve predefined categories. Presence compares 6,204 paper--category units (517 papers); conditional alignment compares 944 units where both coders identified a category-level claim. The coders need not have selected identical verbatim passages.}

\label{tab:annotation-record-concordance}

\centering\small
\setlength{\tabcolsep}{4pt}
\begin{tabular}{@{}lrrr@{}}
\toprule
\textbf{Comparison} & \textbf{Agreed / total} & \textbf{Agreement} & {\bf Nominal $\kappa$}\\
\midrule
Claim presence & 5,213 / 6,204 & 84.03\% & 0.5544\\
Conditional alignment & 82 / 944 & 8.69\% & $-0.0092$\\
\bottomrule
\end{tabular}

\end{table}

The low alignment agreement cannot be interpreted as the frequency of unsupported claims. Matching a paper and category does not ensure that the experts selected the same proposition. Qualitative content analysis distinguishes this \emph{unitisation} problem---identifying the text to be assessed---from differences in applying a code to an agreed unit~\cite{campbell2013unitization}. It also distinguishes independent consistency from agreement reached after examining disagreements~\cite{oconnor2020intercoder}. These distinctions motivate closer inspection of the sources rather than deciding that either expert is generally more accurate. We report no confidence interval that treats categories within a paper as independent observations.

\subsection{Structured Claim--Evidence Adjudication}
\label{sec:rq5-adjudication}
We use \emph{structured claim--evidence adjudication} to examine how claim selection and evidence interpretation affect 24 selected cases. The assessment applies predefined categories and evidence criteria to explicit focal statements, following a directed qualitative content-analysis approach~\cite{hsieh2005content}. Its unit is the proposition and the evidence offered for it, rather than the overall quality of a paper or the capability of a detector in every setting.

The selection includes ten aligned/partial disagreements, six other conditional-alignment disagreements, four alignment agreements and four presence disagreements, with one case per paper. The deterministic selection was fixed before source inspection for adjudication; inaccessible or difficult evidence did not lead to replacement. For each paper, the assessment identifies a focal claim, its population and capability scope, relevant methods and results, and an explicit rationale under those criteria. The lead investigator reviewed the source-linked assessments and approved the resulting decisions. Appendix~\ref{app:postreview-adjudication} describes the procedure, assistance used and source identities.

The outcomes are four directly supported claims (A2), eleven with partial support or an unresolved evaluation boundary (A1), five present claims lacking the required evidence (A0), and four cases without a sufficiently explicit claim in the selected category (AN). These counts describe the selected cases only. They neither update the agreement statistics nor estimate proportions in the 517-paper collection. An A0 decision concerns the evidence available for the particular claim, not proof that the detector lacks the capability.

The cases illustrate distinct interpretive issues. \emph{Claim polarity} matters: Lian et al. report that particular continual-learning methods struggle under constructed distribution shifts~\cite{adjudication10}. Observed deterioration supports that negative finding; successful drift recovery is not required to substantiate a claim about failure. Conversely, \emph{claim scope} can be narrower than a reader's preferred validation standard. Puli and Nulaka report benchmark classification improvements~\cite{adjudication05}; lack of live deployment is not itself a defect in that narrow claim. Our partial-support decision instead concerns whether the fitting and evaluation boundaries are sufficiently recoverable.

\emph{Measured proxies and operational evidence} also differ. He et al.'s model-size and training-time measurements provide evidence of computational economy, but not target-device inference throughput~\cite{adjudication06}. Ahmad et al. quantify latency and resources in simulation, which supports a simulated-feasibility interpretation rather than measured performance on deployed MANET hardware~\cite{adjudication08}. By contrast, Pham-Quoc et al.'s FPGA implementation directly measures throughput, latency and resources for a specified platform~\cite{adjudication19}. Its scoped hardware-feasibility claim is supported. The distinction is the match between claim and measurement, not whether deployment-related language appears.

Finally, \emph{mentioning a problem is not necessarily claiming to solve it}. The selected static client-heterogeneity study~\cite{adjudication23} does not establish an explicit temporal-drift robustness claim under our category definition. Similarly, discussing rare-attack imbalance does not automatically assert successful detection of classes removed from evaluation~\cite{adjudication12}. These cases show why the focal statement must be identified before its support is graded.

Taken together, the examples show why identifying the proposition must precede grading its support. A negative finding, a benchmark-specific improvement and a proposed operational use call for different evidence even when they share a broad robustness or deployment category. The adjudication makes those distinctions explicit for the selected focal claims; it does not establish either expert's unrecorded reasons for a different judgement. Source-traceability limits are detailed in Appendix~\ref{app:postreview-adjudication}.

\subsection{Reporting Requirements Grounded in the Measurements}
\label{sec:rq5-reporting-spec}
Table~\ref{tab:postreview-reporting-spec} connects required reporting information to the ambiguity it resolves. The empirical findings directly motivate disclosing class support by partition, metric averaging and absence handling, the selection data, thresholds and class-specific errors. The source assessments add the need to distinguish a measured result from a broader proposed use and to retain traceable evidence when assessing that distinction.
\begin{table}[!htb]
\centering\small
\caption{Information needed to interpret the tested comparisons and reviewed claims. The justification identifies evidence from this study, not proof of a universal minimum standard. Reporting a choice does not require using the same choice in every paper.}
\label{tab:postreview-reporting-spec}
\setlength{\tabcolsep}{4pt}
\begin{tabularx}{\linewidth}{@{}p{.24\linewidth}XX@{}}
\toprule
Report & Interpretive question & Evidence or rationale\\
\midrule
Artifact, features and task & Which version, predictors and final classes produced the result? & Family/artifact distinction (RQ1); residual population differences (RQ2).\\
Partitions and class supports & Which classes and observations occur in TRAIN, VALIDATION and TEST? & Chronological composition and low-support class sensitivity (RQ3).\\
Preprocessing and selection scope & Which data fitted transformations, chose configurations or set stopping rules? & Recoverability limits (RQ1) and assessed in-domain claims.\\
Threshold and metric definition & Which decision rule, averaging convention and absent-class treatment define the score? & P0/P1 ordering, score-ranking contrasts and taxonomy sensitivity (RQ3).\\
Error denominators and references & How many attacks are detected, which classes are missed, and how many benign flows trigger alarms? & Constant-prediction references; category errors and transfer failure modes.\\
Transfer and deployment scope & What crosses domains unchanged; which hardware, arrival load or novelty boundary is tested? & Unchanged-transfer design (RQ4); claim-specific assessment (RQ5).\\
Exact claim and evidence link & Is the statement a measured outcome, motivation, proposal or negative finding? & Claim-scope distinctions and evidence traceability (RQ5).\\
\bottomrule
\end{tabularx}
\end{table}

This is a reporting specification, not a demand that all papers adopt the same dataset, split or operating point. A narrowly scoped in-domain result need not demonstrate every deployment property. It should, however, state the configuration that makes its result interpretable. Broader claims require the corresponding additional evaluation. The specification is evidence-grounded rather than a proven necessary-and-sufficient standard for all NIDS research.

\subsection{Implications for Interpretation}
\label{sec:rq5-empirical}
\label{sec:rq5-takeaway}
A result becomes interpretable when its experimental configuration and its claimed capability can be read together. The detector experiments show why changing a population, class set or threshold can alter the comparison; the adjudicated cases show why the same reported evidence can be adequate for a narrow claim yet inadequate for a broader one. Reporting the configuration is therefore necessary but not sufficient: the statement itself must identify what was measured. Distinguishing missing experimental information from uncertainty in claim selection or assessment keeps the recommendations directed at the actual interpretive problem, rather than treating every disagreement as evidence against the paper.

\section{Discussion and Limitations}
\label{sec:discussion}
\label{sec:limitations}
The study connects three levels of evidence: benchmark use in research, sensitivity of concrete detector comparisons, and interpretation of the resulting claims. This connection is its main contribution. A dataset survey can describe available traffic, and a transfer experiment can show an external performance loss; neither alone explains which reported choices are needed to interpret a detector's apparent advantage. Our combined results identify consequential choices and distinguish them from claims that the measurements do not test.

\subsection{The Comparison, Not Just the Detector, Is the Unit of Interpretation}
\label{sec:discussion-comparison}
The CSE example provides the clearest illustration. Under fixed configurations, chronological evaluation reverses LR/RF ordering. The label-support analysis shows that the later attack population differs from training at the native-category level. With validation-selected models, the operating policy changes the ordering without changing their test scores or population: RF remains below LR at 0.5 but slightly exceeds it with validation-selected thresholds. Both still miss about 90\% of attacks. A single higher score cannot distinguish these population, decision-policy and detection-capability questions.

This is not an argument for one universally stricter benchmark. Balancing the test subset changes the evaluated population while holding the detector fixed. Class removal changes the task as well as training and evaluation. The small duplicate-control effect applies to a particular definition of equality. These contrasts have different meanings and cannot be combined into one penalty for benchmark difficulty. Reporting the intervention and both conditions is more informative than labelling one score optimistic and the other realistic~\cite{arp2022dosdonts,pendlebury2019tesseract,scheitle2018toplists}.

\subsection{Scope of the Empirical Evidence}
\label{sec:discussion-scope}
The three benchmark families were prespecified and their use estimates establish relevance within the searched corpus, not dominance over all alternative datasets. Their NF-v3 artifacts cover only a small part of operational traffic and exclude payload and host telemetry. A common schema controls representation vocabulary without equating collection conditions or label meanings. Dataset-origin classification measures residual separability, not the features causing an intrusion detector to fail. Investigating such mechanisms would require controlled feature or population interventions rather than marginal distribution descriptions alone. Two interpretation limits also apply to the structural analysis: unverified timestamp timezone semantics restrict comparisons to within-dataset ordering, and code-valued fields are compared as recorded categories where a version-consistent application mapping is unavailable. We do not infer particular applications from those codes.

The chronology comparison combines time with traffic and attack-composition changes. In the selected CSE and ToN tests, every attack has a native category absent from training; some of those categories occur in validation. UNSW instead retains all test attack categories in training. These observations help diagnose the populations but neither isolate causality nor establish historical novelty. Additional chronological cutoffs and campaign-resolved populations were not evaluated. Pair separation also leaves some hosts shared, while exact full-record duplicate removal leaves near-duplicates and reduced-view collisions.

The fixed-configuration comparisons describe specified learning pipelines, while validation selection describes a bounded procedure for choosing their settings and operating points. The candidate search is sequential rather than joint or exhaustive. Its design followed inspection of the fixed-setting results and reuses their held-out populations; it is therefore an exploratory sensitivity analysis, even though configurations and thresholds were selected using validation data alone. RF seed variation does not quantify uncertainty over networks, time boundaries or alternative samples. The supplementary Transformer also covers a limited set of conditions with different context and preprocessing, and its transfer analysis uses different target rows. Together these analyses extend the observed comparisons without establishing architecture-level superiority.

Binary cross-dataset transfer tests an unchanged source-fitted system under combined population differences. It does not demonstrate recognition of the same attacks under matched network conditions. Target calibration and adaptation are outside that comparison. Pooling sources changes both sample size and source composition, so the CSE gain cannot be assigned to diversity alone. None of these experiments establishes behaviour-held-out detection, historical zero-day capability, online drift recovery or live-deployment readiness.

\subsection{Limits of Literature and Claim Assessment}
\label{sec:discussion-literature}
RQ1 is bounded to the stated English-language, peer-reviewed search corpus and period. Sampling intervals condition on the recorded unresolved-use assignments. Completion ranges and evidence bounds describe different uncertainties; they do not form a joint confidence interval or account for undiscovered uses, source-access failures and coding errors. We cannot always distinguish author omission from inaccessible, incompletely reviewed or contradictory evidence, and report-level nonretrieval is not quantified. Investigator checks supplement AI-assisted extraction, but the corpus was not independently double-coded in full.

The expert comparison measures agreement at paper--category level, whereas adjudication evaluates explicit focal statements in selected cases. Prior labels were visible and the lead investigator was responsible for the adjudicated decisions. Neither supplies a representative estimate of unsupported claims or an independent validation of annotation accuracy. In particular, incomplete passage records prevent matching every expert judgement to an exact shared statement. The methodological lesson is to distinguish claim selection, claim interpretation and evidence sufficiency, rather than assume all disagreement has the same origin~\cite{campbell2013unitization,oconnor2020intercoder}.

\subsection{Consequences for Reporting and Future Comparisons}
\label{sec:discussion-reporting}
A useful report should permit reconstruction of the comparison, not merely its final score. The artifact and feature definition identify the input; class support, prevalence and partitioning identify the population and task; fitting and selection scope identify what information the system could use; and metrics, thresholds and class-specific errors identify how success was judged. A claim should then remain within that evaluation boundary or be supported by additional evidence.

These requirements do not prescribe one threshold, class set or partition for every study. They make differences between studies explicit. Without the relevant configuration information, an apparent improvement cannot confidently be attributed to the detector rather than a changed comparison. Our results demonstrate that issue within the tested settings; they neither estimate a universal dataset contribution to performance nor determine whether an individual prior novelty claim is invalid.

\section{Conclusion}
\label{sec:conclusion}
We examined how public NIDS benchmark use, experimental configuration and reporting affect the interpretation of detector comparisons. The literature analysis establishes use of three prespecified families while retaining uncertainty about several evaluation practices. Harmonised features make empirical comparisons possible but leave substantial differences between traffic populations. Partitioning, prevalence, class definitions and transfer direction then alter what a score represents.

The CSE comparison demonstrates that model ordering depends on the operating policy as well as the partition. RF trails LR chronologically at threshold 0.5 even after bounded configuration selection, but slightly exceeds LR under validation-selected thresholds on the same test population. Both systems nevertheless miss most attacks, including every Bot observation. Model rank, operating policy and class-specific detection must therefore be reported together.

Structured assessment of published claims adds a complementary lesson: the evidence must address the actual proposition, not a broader capability inferred by the reader. We recommend reporting enough information to reconstruct the artifact, population, task, evaluation boundary, selection procedure and operating point, then matching the claim to that comparison. This supports more interpretable NIDS research without implying that any one dataset or evaluation design can establish every form of generalisation.

\label{page:lasttechnical}
\bibliographystyle{splncs04}
\bibliography{references}
\appendix
\renewcommand{\theHsection}{\Alph{section}}
\section{Literature Search Accounting}
\label{app:search-accounting}
The two streams identified 92,584 broad-search and 16,729 target-alias retrieval occurrences: 109,313 raw occurrences in total. Removing 111 post-cutoff occurrences left 109,202 in-window occurrences. Identity resolution yielded 48,919 screening records: 47,903 broad-search members and 1,016 alias-only records. The retained full-text set contains 27,397 broad-search and 727 alias-only records. The 12,869 eligible broad-search papers define the primary family-use denominator. Alias-only records form a separate discovery stratum; final alias-only eligibility and unique-any-target use are not estimated. Report-level nonretrieval is not quantified, because access and provenance statuses do not supply an equivalent count of reports sought but not retrieved.

\begin{table}[H]

\caption{Evidence-identification bounds (\%) for five documented
evaluation conditions, computed separately within each benchmark family. Original design weights (1 for enumerated records; $N_d/200$ for sampled records in family $d$) remain fixed while unresolved eligibility and evidence states vary. Bounds are not confidence intervals.}

\label{tab:rq1b-family-sensitivity}
\centering\small
\begin{tabular}{@{}lrrr@{}}
\toprule
\textbf{Documented condition} & \textbf{UNSW (\%) }& \textbf{CSE (\%)} & \textbf{ToN (\%)}\\
\midrule
Artifact & 3.04--100.00 & 2.30--100.00 & 0.79--100.00\\
Split & 5.37--82.59 & 6.72--69.54 & 5.94--71.91\\
Time/entity & 2.26--12.79 & 1.41--13.05 & 2.76--13.38\\
Duplicates & 0.19--100.00 & 2.16--100.00 & 4.48--100.00\\
Transfer & 0.08--30.88 & 0.89--38.04 & 0.21--41.75\\
\bottomrule
\end{tabular}
\end{table}

\section{Partition Membership and Reproducibility}
\label{app:reproducibility}
The input artifacts and saved partition files are identified by SHA-256 checksums. These file checksums verify exact bytes; they do not assign records to partitions. For the source-classification and primary transfer memberships, assignment uses DuckDB 1.4.4's built-in typed variadic \texttt{hash()} of the 35 ordered predictors modulo 100, assigning bucket ranges 0--59, 60--79, and 80--99 to training, validation, and test, with types inferred separately from the source CSVs. A second hash over all 53 fields and both labels orders eligible rows within each source/split quota; labels are not classifier inputs and impose no class quotas. Nonidentical ties are ordered by those fields, while exact duplicates remain order-equivalent. Quota selection may retain only part of a repeated-vector group, but identical 35-feature vectors cannot cross partitions. Materialized split files and SHA-256 digests fix membership independently of DuckDB hash behaviour in later versions. Seed SDs quantify algorithmic variability, not independent network uncertainty.

\noindent\textbf{Primary model configurations.}
Table~\ref{tab:model-config} specifies the fixed LR and RF settings used for the primary empirical comparisons. \begin{table}[H]
\caption{Primary model configurations. All learned preprocessing is fitted on training data only. RF SDs describe variation across the three listed seeds, not independent network samples.}
\label{tab:model-config}
\centering\small
\begin{tabularx}{\linewidth}{@{}lX@{}}
\toprule
\textbf{Model} & C\textbf{onfiguration} \\
\midrule
Logistic Regression & $L_2$ penalty; $C=1$; \texttt{lbfgs}; 1,000 maximum iterations; no class weighting except in the designated weighting condition. Median imputation with missingness indicators, followed by standardisation. Binary logistic loss for two classes and multinomial loss for three or more. \\
Random Forest & 200 trees; unrestricted depth; minimum leaf size 2; square-root feature sampling; bootstrap enabled. Median imputation with missingness indicators, without scaling. Seeds: 20260828, 20260829, 20260830. \\
\bottomrule
\end{tabularx}
\end{table}

The main text reports the numerical comparisons.
Appendix~\ref{app:transformer} details the supplementary sequence
construction and preprocessing.

\section{Supplementary Sequence-Aware Robustness Analysis}
\label{app:transformer}

The supplementary model tests selected chronology and transfer patterns using short flow sequences. Configurations and model selection preceded held-out evaluation. Tables~\ref{tab:transformer-rq3} and~\ref{tab:transformer-transfer} report all four dataset--split comparisons, three external directions, and three source references.

\paragraph{Context.}
Bidirectionally canonicalized IP/port endpoints plus protocol define groups. Segments restart if a start time exceeds the running maximum previous end by more than 60~s. Each target has at most seven same-segment, same-partition context flows with strictly earlier starts, producing an eight-position, left-zero-padded masked sequence. Equal-time flows cannot contextualize one another. Context may recur within but never across partitions. Groups approximate connections, not native sessions; the availability of completed flow features at online prediction time is not established.

\paragraph{Inputs and preprocessing.}
The 35 numerical predictors include average directional throughputs but exclude non-finite byte-rate fields, addresses, ports, protocol, timestamps, grouping fields and native labels; no additional missingness indicators are used. Non-finite values become missing. Medians, post-imputation means and population SDs are fitted on unique selected training targets, not repeated context; zero SDs become one. The same source transformation applies to every token.

\paragraph{Model.}
A 35-to-64 projection with sinusoidal positions feeds two pre-normalization encoder layers (four heads, 64--128--64 feed-forward with Gaussian error linear unit activation, dropout 0.1). Causal/padding masks restrict attention; padded states reset after each layer. Layer normalization and a scalar head use the target token.

\paragraph{Training and checkpoint selection.}
We minimise unweighted binary cross-entropy on logits using AdamW with learning rate $3\times10^{-4}$, weight decay $10^{-4}$, batch size 512, and gradient-norm clipping at 1.0, without a learning-rate scheduler. Training uses seeds 20260901, 20260902 and 20260903 and runs for at most 25 epochs. Early stopping maintains a validation-loss reference: a decrease greater than $10^{-4}$ resets the patience counter and updates that reference; training stops after four consecutive epochs without such a decrease. Independently of this patience rule, the checkpoint with the lowest validation binary cross-entropy over all completed epochs is retained. Neither checkpoint nor threshold selection uses TEST; the classification threshold remains 0.5.

\paragraph{Execution environment.}
Python~3.13.2, NumPy~2.3.1, pandas~2.3.0, DuckDB~1.4.4, PyTorch~2.7.1, CUDA~12.6, NVIDIA H100 PCIe GPU; configurations and code are hash-identified.

\paragraph{Evaluation populations.}
RQ3 retains primary CSE/UNSW random and chronological targets but adds
same-partition context. Attack prevalences are 12.8900/7.6917\% (CSE) and
5.2583/8.6650\% (UNSW). Prevalence and context also vary, so chronology is not causally isolated. RQ4 uses distinct 180,000/60,000/60,000
training/validation/test target populations per source. Source-fitted
preprocessing, checkpoint and threshold remain unchanged for CSE-to-ToN,
ToN-to-UNSW, and UNSW-to-ToN. These are not identical-row LR/RF architecture comparisons.
\FloatBarrier
\begin{table}[H]

\caption{Supplementary Transformer split sensitivity. Macro-F1 is mean $\pm$
sample SD over seeds 20260901, 20260902, and 20260903; the final column lists
individual seed values in that order. CSE and UNSW use 180,000/60,000/60,000
selected training/validation/test targets per condition.}
\label{tab:transformer-rq3}

\centering\small
\setlength{\tabcolsep}{5pt}
\begin{tabular}{@{}llcl@{}}
\toprule
\textbf{Dataset} & \textbf{Evaluation} & \textbf{Macro-F1} & \textbf{Per-seed Macro-F1} \\
\midrule
CSE & Random-row & $0.979917\pm0.000314$ & 0.979911, 0.980234, 0.979607 \\
CSE & Chronological & $0.565980\pm0.005036$ & 0.568676, 0.560169, 0.569094 \\
UNSW & Random-row & $0.998523\pm0.000385$ & 0.998746, 0.998746, 0.998078 \\
UNSW & Chronological & $0.998876\pm0.000161$ & 0.999052, 0.998841, 0.998736 \\
\bottomrule
\end{tabular}

\end{table}

\begin{table}[H]

\caption{Supplementary Transformer transfer in three external directions
and their within-source references. The middle column reports mean
Macro-F1 $\pm$ sample SD across three prespecified training seeds;
the last column reports the corresponding TEST Macro-F1 values for
seeds 20260901, 20260902, and 20260903, in that order. Source-fitted
preprocessing, checkpoints, and threshold remain unchanged at transfer.
Sequence target populations differ from primary LR/RF tests.}

\label{tab:transformer-transfer}
\centering\small
\setlength{\tabcolsep}{5pt}
\begin{tabular}{@{}lcl@{}}
\toprule
\textbf{Source $\rightarrow$ target} & \textbf{Macro-F1} & \textbf{Per-seed Macro-F1} \\
\midrule
CSE $\rightarrow$ CSE & $0.951912\pm0.004472$ & 0.954706, 0.946755, 0.954276 \\
CSE $\rightarrow$ ToN & $0.737657\pm0.024579$ & 0.720174, 0.765760, 0.727036 \\
ToN $\rightarrow$ ToN & $0.930236\pm0.002199$ & 0.932775, 0.929010, 0.928923 \\
ToN $\rightarrow$ UNSW & $0.361988\pm0.001571$ & 0.363803, 0.361081, 0.361080 \\
UNSW $\rightarrow$ UNSW & $0.998796\pm0.000919$ & 0.999361, 0.999290, 0.997735 \\
UNSW $\rightarrow$ ToN & $0.857770\pm0.002475$ & 0.857090, 0.860515, 0.855707 \\
\bottomrule
\end{tabular}

\end{table}

\FloatBarrier
\section{Ethics}
\label{app:ethics}
This study analyses public benchmark traffic, scholarly metadata, and published reports; it performs no active probing of third-party networks. AI assistance supported literature screening, evidence-linked extraction and quality assurance, with investigator source checks and targeted human adjudication. The two independently working, blinded human coders compared in Section~\ref{sec:rq5-concordance} are distinct from this AI-assisted workflow. Generative AI also assisted with analysis-code development and manuscript drafting and editorial revision. The authors reviewed the incorporated outputs and take responsibility for the final content.

An ancillary source register accompanies this preprint; Appendix~\ref{app:postreview-adjudication} describes its contents. The manuscript supplies the reported methods and numerical summaries, but the ancillary material is not a computational reproducibility package: code, prepared flow data, fitted models, per-flow scores and individual expert annotation records are not included. The upstream NF-v3 datasets~\cite{luay2026timematters} remain externally hosted; neither those datasets nor publisher PDFs are redistributed here.

\section{Literature Evidence and Concordance Sensitivities}
\label{app:literature-sensitivity}

The fixed-weight family evidence bounds follow Table~\ref{tab:rq1b-evidence-bounds}; unknowns must not be equated with author omissions. For the human-annotation sensitivity analysis, R is the primary paired-record comparison (517 papers, 6,204 paper--category units), and R-E restricts that comparison by eligibility (515 papers, 6,180 units).
S is an expanded sensitivity comparison that incorporates three
separately documented coder-A-side records (520 papers, 6,240 units), and S-E is its eligibility-restricted version (516 papers, 6,192 units). Conditional alignment compares 944 mutually positive units for R and S, and 941 for R-E and S-E. Categories C1--C12 denote in-domain effectiveness; rare attacks; future traffic; new hosts/sessions; cross-network generalisation; zero-day/unseen attacks; low false alarms or deployment realism; real-time/deployment readiness; online adaptation; drift robustness; adversarial robustness; and unspecified general robustness. A2/A1/A0 indicate aligned/partial/not demonstrated;
``--'' means no mutual claim. Comparison is by category, not necessarily identical claim spans or adjudicated truth.

Across R, R-E, S, and S-E, pooled claim-presence agreement ranges
from 83.98\% to 84.04\% (nominal $\kappa$: 0.5531--0.5544);
conditional evidence-alignment agreement ranges from 8.69\% to
8.71\% ($\kappa$: $-0.0094$ to $-0.0092$). The pooled primary results are reported in Table~\ref{tab:annotation-record-concordance}.
Category-level contingency records are not included in the ancillary material for this version.

\Needspace{28\baselineskip}
\section{Claim-Specific Evaluation Conditions}
\label{app:claim-evidence-conditions}

Table~\ref{tab:rq5-evidence} maps each claim scope to necessary evaluation conditions and examples of insufficient evidence. These are methodological requirements, not a hierarchy of benchmark quality or guarantees of operational validity. The table supplements Section~\ref{sec:rq5-rules}; it does not estimate the prevalence of evaluation practices.

\begin{table}[H]
\centering
\caption{Necessary evidence conditions for each claim scope;
these do not guarantee validity or estimate prevalence.}
\label{tab:rq5-evidence}

\small
\setlength{\tabcolsep}{4pt}
\renewcommand{\arraystretch}{1.05}
\begin{tabular}{@{}
    >{\raggedright\arraybackslash}p{0.18\textwidth}
    >{\raggedright\arraybackslash}p{0.43\textwidth}
    >{\raggedright\arraybackslash}p{\dimexpr0.39\textwidth-16pt\relax}
    @{}}
\toprule
\textbf{Claim scope} & \textbf{Required evaluation boundary} & \textbf{Insufficient alone} \\
\midrule
Closed-set in-domain
& Test excluded from preprocessing, fitting, and model/threshold selection; class support and metric defined.
& Training/validation scores; test-influenced selection. \\

Rare/low-support attacks
& Rarity basis, retained test support, and per-class results reported.
& Aggregate accuracy/F1; rare-class removal. \\

Future traffic
& Chronological holdout or evaluation before each online update.
& Random-row holdout. \\

New hosts/sessions
& Separation at the claimed host or session unit.
& Pair separation alone. \\

Direct transfer
& Source-fitted preprocessing, model, and operating point unchanged on an external target.
& Retraining, target adaptation, or shared features alone. \\

Held-out domain
& Target domain excluded from all fitting and selection in multi-source training.
& Test rows from a domain used in fitting. \\

Unseen behaviour
& Behaviour withheld throughout development and explicitly tested; historical novelty established for literal zero-day claims.
& Held-out known-class rows; transfer alone. \\

Operational false alarms
& Benign population, false-positive denominator, detection performance, and workload specified.
& Low FPR/high F1 without population context. \\
\bottomrule
\end{tabular}

\end{table}

\section{Class Support and Constant-Prediction References}
\label{app:postreview-support}
These summaries describe the fixed-configuration populations and results without changing their partition memberships, predictors or labels. Tables~\ref{tab:postreview-support-cse}--\ref{tab:postreview-support-unsw}
report supports in the selected random-row (R0) and chronological (R1) populations,
not in the complete time-bounded raw pools. The training, validation and test partitions contain 180,000, 60,000 and 60,000 rows, respectively. Labels are displayed in a readable
form without merging categories; \texttt{Infilteration} retains the source spelling.
The retained native labels are metadata for these binary experiments, not model
predictors. Absence from a selected partition is not a claim of zero-day novelty.

\begin{table}[!htbp]
\centering\footnotesize
\caption{CSE-CIC-IDS2018 native-label support in the selected memberships.}
\label{tab:postreview-support-cse}
\setlength{\tabcolsep}{3pt}
\begin{tabularx}{\linewidth}{@{}>{\raggedright\arraybackslash}Xrrrrrr@{}}
\toprule
 & \multicolumn{3}{c}{Random-row (R0)} & \multicolumn{3}{c}{Chronological (R1)}\\
Native label & Train & Val. & Test & Train & Val. & Test\\
\midrule
Benign & 156,551 & 52,381 & 52,266 & 147,028 & 58,753 & 55,385 \\
Bot & 1,819 & 584 & 642 & 0 & 0 & 3,050 \\
Web brute force & 11 & 2 & 7 & 19 & 1 & 0 \\
XSS brute force & 3 & 2 & 0 & 5 & 0 & 0 \\
DDoS HOIC & 9,354 & 2,970 & 3,055 & 15,388 & 0 & 0 \\
DDoS LOIC-UDP & 34 & 17 & 11 & 62 & 0 & 0 \\
DDoS LOIC-HTTP & 2,560 & 849 & 879 & 4,295 & 0 & 0 \\
DoS GoldenEye & 540 & 180 & 184 & 903 & 0 & 0 \\
DoS Hulk & 864 & 356 & 306 & 1,531 & 0 & 0 \\
DoS SlowHTTPTest & 945 & 320 & 322 & 1,588 & 0 & 0 \\
DoS Slowloris & 325 & 99 & 100 & 522 & 0 & 0 \\
FTP brute force & 3,549 & 1,104 & 1,111 & 5,774 & 0 & 0 \\
Infilteration & 1,705 & 549 & 563 & 0 & 1,246 & 1,565 \\
SQL injection & 5 & 0 & 3 & 8 & 0 & 0 \\
SSH brute force & 1,735 & 587 & 551 & 2,877 & 0 & 0 \\
\midrule
Total & 180,000 & 60,000 & 60,000 & 180,000 & 60,000 & 60,000 \\
\bottomrule
\end{tabularx}
\end{table}

\begin{table}[!htbp]
\centering\footnotesize
\caption{ToN-IoT native-label support in the selected memberships.}
\label{tab:postreview-support-ton}
\setlength{\tabcolsep}{3pt}
\begin{tabularx}{\linewidth}{@{}>{\raggedright\arraybackslash}Xrrrrrr@{}}
\toprule
 & \multicolumn{3}{c}{Random-row (R0)} & \multicolumn{3}{c}{Chronological (R1)}\\
Native label & Train & Val. & Test & Train & Val. & Test\\
\midrule
Backdoor & 1,342 & 451 & 439 & 0 & 0 & 2,239 \\
Benign & 109,879 & 36,624 & 36,453 & 131,660 & 24,228 & 27,049 \\
ddos & 27,202 & 8,924 & 9,114 & 27,127 & 18,064 & 0 \\
dos & 1,342 & 490 & 434 & 2,261 & 0 & 0 \\
injection & 2,458 & 806 & 800 & 4,061 & 0 & 0 \\
mitm & 43 & 7 & 15 & 0 & 0 & 66 \\
password & 10,435 & 3,461 & 3,518 & 0 & 17,393 & 0 \\
ransomware & 28 & 16 & 5 & 0 & 0 & 50 \\
scanning & 8,843 & 2,979 & 3,075 & 14,891 & 0 & 0 \\
xss & 18,428 & 6,242 & 6,147 & 0 & 315 & 30,596 \\
\midrule
Total & 180,000 & 60,000 & 60,000 & 180,000 & 60,000 & 60,000 \\
\bottomrule
\end{tabularx}
\end{table}

\begin{table}[!htbp]
\centering\footnotesize
\caption{UNSW-NB15 native-label support in the selected memberships.}
\label{tab:postreview-support-unsw}
\setlength{\tabcolsep}{3pt}
\begin{tabularx}{\linewidth}{@{}>{\raggedright\arraybackslash}Xrrrrrr@{}}
\toprule
 & \multicolumn{3}{c}{Random-row (R0)} & \multicolumn{3}{c}{Chronological (R1)}\\
Native label & Train & Val. & Test & Train & Val. & Test\\
\midrule
Analysis & 100 & 23 & 31 & 62 & 35 & 57 \\
Backdoor & 358 & 124 & 96 & 412 & 18 & 149 \\
Benign & 170,253 & 56,812 & 56,845 & 174,608 & 54,490 & 54,801 \\
DoS & 484 & 169 & 150 & 229 & 314 & 259 \\
Exploits & 3,254 & 1,099 & 1,080 & 1,699 & 1,965 & 1,774 \\
Fuzzers & 2,575 & 825 & 824 & 1,487 & 1,427 & 1,309 \\
Generic & 1,468 & 469 & 499 & 691 & 888 & 859 \\
Reconnaissance & 1,300 & 428 & 413 & 683 & 755 & 708 \\
Shellcode & 199 & 46 & 59 & 124 & 103 & 77 \\
Worms & 9 & 5 & 3 & 5 & 5 & 7 \\
\midrule
Total & 180,000 & 60,000 & 60,000 & 180,000 & 60,000 & 60,000 \\
\bottomrule
\end{tabularx}
\end{table}

\begin{table}[!htbp]
\centering\small
\caption{External-transfer Macro-F1 and target-specific always-benign references.
RF entries are the fixed-configuration three-seed means. The constant reference has zero
attack recall; exceeding or falling below it is not a complete operational comparison.}
\label{tab:postreview-transfer-references}
\begin{tabular}{@{}lrrr@{}}
\toprule
Source $\to$ target & LR & RF & Always benign\\
\midrule
CSE $\to$ ToN & 0.7962 & 0.3218 & 0.3291 \\
CSE $\to$ UNSW & 0.4689 & 0.4830 & 0.4838 \\
ToN $\to$ CSE & 0.4078 & 0.4541 & 0.4676 \\
ToN $\to$ UNSW & 0.5146 & 0.4855 & 0.4838 \\
UNSW $\to$ CSE & 0.4151 & 0.4256 & 0.4676 \\
UNSW $\to$ ToN & 0.8601 & 0.8577 & 0.3291 \\
\bottomrule
\end{tabular}
\end{table}

\FloatBarrier
\section{Validation-Based Sensitivity: Selection and Class-Specific Errors}
\label{app:postreview-tuning}
The validation-selected models use the same random and chronological memberships as the fixed-configuration comparisons, but their settings and thresholds follow the selection procedure below. Each condition retains 180,000 TRAIN, 60,000 VALIDATION and 60,000 natural TEST rows. The candidate grid is specified in Section~\ref{sec:method-postreview-tuning}. LR uses L2-regularised \texttt{lbfgs}, at most 1,000 iterations and no class weighting; RF uses 200 bootstrap trees, square-root feature sampling and no class weighting. Training-only median imputation includes missingness indicators; LR additionally uses training-only standardisation.

RF candidate selection uses seed 20261224. The selected configuration is additionally fitted with seeds 20261225 and 20261226. Configuration ties favour smaller $C$ for LR; RF ties favour smaller finite depth (unrestricted treated as infinity), then larger minimum leaf size, then candidate identifier. The P1 threshold search evaluates every distinct validation score boundary with attack predicted for score at least the threshold, plus an all-benign sentinel; ties choose the largest threshold. Configurations and thresholds are fixed from validation data before test scoring of the selected models. Failed or nonconverged candidates would remain excluded, but all 32 planned fits succeeded.

The selected LR regularisation is $C=10$ for both CSE partitions and $C=1$ for both UNSW partitions. RF selects depth 16 with minimum leaf size 2 for both CSE partitions and random-row UNSW. For chronological UNSW, RF selects unrestricted depth with minimum leaf size 10. These settings are chosen before applying either P0 or P1; the policies do not trigger a second configuration search.

This analysis used Python 3.13.2, scikit-learn 1.9.0, NumPy 2.5.2, pandas 3.0.5, SciPy 1.18.1, joblib 1.5.3 and DuckDB 1.5.5. These versions describe the validation-selected analysis, not the Transformer environment. The selection rules and numerical summaries are reported here and in the main text. Fitted models and per-flow score files are not included in this submission.

Table~\ref{tab:postreview-cse-native} reports every chronological CSE selected model/policy. Each has 3,050 Bot, 1,565 Infilteration and 55,385 benign TEST observations. All attack detections are Infilteration. These counts refer to the validation-selected models, not the fixed-configuration systems.

\begin{table}[!htbp]
\centering\small
\caption{Chronological CSE per-run outcomes for the validation-selected models. Thresholds are rounded here; the full-precision values are retained in the recorded threshold specification. Bot detections are zero in every row. TP denotes detected attacks; FP denotes benign false positives.}
\label{tab:postreview-cse-native}
\setlength{\tabcolsep}{4pt}
\begin{tabular}{@{}llrrrr@{}}
\toprule
Model/seed & Policy & Threshold & Macro-F1 & TP & FP\\
\midrule
LR & P0 & 0.500000 & 0.565618 & 448 & 223\\
LR & P1 & 0.495414 & 0.565556 & 448 & 226\\
RF 20261224 & P0 & 0.500000 & 0.480072 & 1 & 33\\
RF 20261224 & P1 & 0.045884 & 0.567785 & 470 & 305\\
RF 20261225 & P0 & 0.500000 & 0.480072 & 1 & 33\\
RF 20261225 & P1 & 0.081563 & 0.571388 & 460 & 53\\
RF 20261226 & P0 & 0.500000 & 0.480072 & 1 & 33\\
RF 20261226 & P1 & 0.092000 & 0.570748 & 456 & 49\\
\bottomrule
\end{tabular}
\end{table}

The native-class analysis reports binary errors within each native category; it does not fit a multiclass detector. False-positive rates must be compared with attack recall rather than treated as stand-alone deployment evidence. The absence of Bot detections does not establish a causal property of that label, nor does Infilteration recall prove why its observations receive different scores.

\FloatBarrier
\section{Claim--Evidence Adjudication: Sources and Procedure}
\label{app:postreview-adjudication}
The retrospective assessment follows a deductive, claim-specific content-analysis approach~\cite{hsieh2005content}. A focal statement is interpreted in context, its claimed population and capability are identified, and the paper's own methods and results are examined against the predefined evidence criteria. This applies the distinction between selecting a textual unit and assigning a judgement to it~\cite{campbell2013unitization}; agreement at paper--category level alone does not establish that the experts selected identical textual units.

The 24-case selection contains ten aligned/partial disagreements, six other alignment disagreements, four alignment agreements and four presence disagreements, with at most one case per paper. Deterministic ordering within those strata was fixed before source assessment for adjudication. Sources were not replaced because evidence was incomplete. Table~\ref{tab:postreview-approved-cases} identifies the assessed studies, selected categories and final focal-claim judgements. The expert annotation records and agreement statistics remain unchanged.

\paragraph{Assessment provenance.}
AI-assisted source examination produced page-linked assessments, which the lead investigator personally reviewed and approved for all 24 cases. The expert labels were visible during adjudication, so the resulting decisions are not independent ratings. We report no post-adjudication reliability coefficient. The categories and evidence expectations were not refitted to improve agreement.

One expert annotation set lacks paper-specific quotations for the selected cases. The other contains 22 claim instances: 20 exact matches after whitespace normalisation and two partial matches; two selected cases lack an instance. The partially matched records concern studies~\cite{adjudication03,adjudication13}; these are not treated as verified historical verbatim quotations. Focal claims were assessed from the preserved source versions; approval of those judgements does not recover unrecorded passage choices. The counts and examples therefore describe the selected assessments, not causes or prevalence of expert disagreement.

Cases 1--10, 11--16, 17--20 and 21--24 correspond to the four selection strata in the order stated above. Category definitions appear in Appendix~\ref{app:literature-sensitivity}. The ancillary file \texttt{assessed\_source\_register.json}, supplied with this arXiv version, provides titles, publication identifiers, source-file SHA-256 hashes, claim categories, approved focal-claim decisions and evidence-page locators for the 24 assessed studies. Publisher PDFs and individual expert returns are not redistributed.

The four directly supported cases comprise a negative continual-learning finding, a scoped few-shot benchmark result, a measured FPGA implementation and a benchmark-specific false-alarm comparison. The four AN decisions distinguish motivation, removed-class context, static client heterogeneity and offline timing from explicit claims in the selected category. These outcomes do not imply that all statements in a study share the same assessment. In particular, evidence supporting a narrow result need not support every proposed application.

\begin{table}[!htbp]
\centering\small
\caption{Adjudicated focal-claim outcomes for the selected studies. The references identify the assessed sources. Evidence pages are one-based physical pages in the assessed PDF version. A2: directly supported; A1: partially supported or unresolved evaluation boundary; A0: required evidence not established; AN: no sufficiently explicit claim in the selected category.}
\label{tab:postreview-approved-cases}
\setlength{\tabcolsep}{5pt}
\begin{tabular}{@{}rllll@{}}
\toprule
Case & Study & Category & Decision & Evidence pages\\
\midrule
1 & \cite{adjudication01} & C1 & A1 & 6--9\\
2 & \cite{adjudication02} & C1 & A1 & 2--4\\
3 & \cite{adjudication03} & C2 & A1 & 6, 8, 11\\
4 & \cite{adjudication04} & C1 & A1 & 3, 5--6\\
5 & \cite{adjudication05} & C1 & A1 & 3, 5\\
6 & \cite{adjudication06} & C8 & A1 & 4--6\\
7 & \cite{adjudication07} & C2 & A1 & 14, 17--24\\
8 & \cite{adjudication08} & C8 & A1 & 8--10\\
9 & \cite{adjudication09} & C1 & A1 & 4--5\\
10 & \cite{adjudication10} & C10 & A2 & 9--13\\
11 & \cite{adjudication11} & C8 & A1 & 5--7\\
12 & \cite{adjudication12} & C2 & AN & 9--15\\
13 & \cite{adjudication13} & C2 & A0 & 10--13\\
14 & \cite{adjudication14} & C11 & A0 & 3--6\\
15 & \cite{adjudication15} & C8 & A0 & 6--10\\
16 & \cite{adjudication16} & C1 & A1 & 5, 7--10\\
17 & \cite{adjudication17} & C1 & A2 & 13--19, 25\\
18 & \cite{adjudication18} & C6 & A0 & 6--9\\
19 & \cite{adjudication19} & C8 & A2 & 7--8, 13--14\\
20 & \cite{adjudication20} & C7 & A2 & 10, 14--15\\
21 & \cite{adjudication21} & C8 & AN & 1--2, 42--47\\
22 & \cite{adjudication22} & C7 & A0 & 3--6\\
23 & \cite{adjudication23} & C10 & AN & 1--3, 5--18\\
24 & \cite{adjudication24} & C8 & AN & 1--2, 5, 8\\

\bottomrule
\end{tabular}
\end{table}

\end{document}